\documentclass[a4paper,11pt]{article}

\usepackage[T1]{fontenc}
\usepackage{lmodern}
\usepackage{microtype}
\usepackage{bm}
\usepackage{amsfonts}
\usepackage{amssymb}
\usepackage{latexsym}
\usepackage{graphicx}
\usepackage{float}
\usepackage{siunitx}
\usepackage{braket}
\usepackage{physics}
\usepackage{cancel}
\usepackage{ascmac}
\usepackage{comment}

\usepackage{appendix}
\usepackage{jheppub,bm,slashed} 
\usepackage[legacycolonsymbols]{mathtools}
\usepackage[usenames,dvipsnames,svgnames,table,x11names]{xcolor}
\usepackage{extarrows}
\usepackage{easybmat}
\usepackage{amsmath,amssymb,array,booktabs,longtable}
\usepackage{amsthm}

\theoremstyle{plain}

\theoremstyle{definition}

\usepackage{tikz}
\usepackage{pgfplots}
\pgfplotsset{compat=1.14}
\usepackage{tikz-3dplot}
\usetikzlibrary{intersections, calc,positioning,decorations.pathreplacing,decorations.pathmorphing,arrows,arrows.meta,patterns,pgfplots.fillbetween,math,matrix,decorations.markings}

\usepackage{multirow}
\usepackage{booktabs} %for \toprule
\usepackage{siunitx} %for \num
\usepackage{tabularx} %for tabularx
\usepackage{tikz-cd}

\newcommand{\R}{\mathbb{R}}

\newcommand{\Sym}{S}
\newcommand{\Alt}{A}
\newcommand{\Hom}{\text{Hom}}

\newcommand{\iso}[2]{\mathbf{#1}_{#2}}
\newcommand{\orbbranch}{\iso{Orb}{E_{8,2}}}

\graphicspath{{./}{figures/}}

\makeatletter
\gdef\@fpheader{}
\makeatother

\preprint{\shortstack[r]{KEK-TH-2898\\ RIKEN-iTHEMS-Report-26}}

\title{A new family and islands of 9d non-supersymmetric heterotic strings}

\author[1,2,3]{Yuta Hamada}

\affiliation[1]{Theory Center, IPNS, High Energy Accelerator Research Organization (KEK), 1-1 Oho, Tsukuba, Ibaraki 305-0801, Japan}
\affiliation[2]{Graduate Institute for Advanced Studies, SOKENDAI, 1-1 Oho, Tsukuba, Ibaraki 305-0801, Japan}
\affiliation[3]{RIKEN Center for Interdisciplinary Theoretical and Mathematical Sciences (iTHEMS), RIKEN, Wako 351-0198, Japan}

\emailAdd{yhamada@post.kek.jp}
\emailAdd{yuta.hamada@riken.jp}

\abstract{
We study non-supersymmetric heterotic string theories in 9d whose internal $\mathcal N=(0,1)$ SCFT is a product $V\otimes\mathcal W$ of a self-dual chiral spin CFT $V$ with $c=31/2$ and an $\mathcal N=(1,1)$ SCFT $\mathcal W$ with $(c_L,c_R)=(3/2,3/2)$.
Using the classification of $V$ and the list of known $\mathcal W$ theories, we identify previously unnoticed connected components of tree-level moduli space of the non-supersymmetric heterotic landscape.
To be specific, we find one new family and $24$ isolated non-supersymmetric heterotic theories in 9d.
All of them contain tachyons at the tree level.
}

\begin{document}
\maketitle
\raggedbottom

\section{Introduction}
While string theory is a promising candidate for a unified theory of quantum gravity and particle physics, one of the challenges is how to break supersymmetry.
The lack of clear signatures of supersymmetry at the LHC motivates us to study non-supersymmetric string theory.
Indeed, since the early days of string theory, it has been known that, even though worldsheet supersymmetry is crucial for the consistency of the superstring, spacetime supersymmetry can be broken, and there are many constructions of this kind~\cite{Rohm:1983aq,Alvarez-Gaume:1986ghj,Dixon:1986iz,Seiberg:1986by,Kawai:1986vd,Itoyama:1986ei,Ginsparg:1986wr,Itoyama:2019yst,Itoyama:2020ifw,Koga:2022qch,Nakajima:2023zsh,Baykara:2024tjr,Angelantonj:2024jtu}.

To extract the physics from string theory, it is important to understand the landscape of string vacua.
For supersymmetric string theory, this understanding has been developed over the years, including the top-down constructions~\cite{Chaudhuri:1995fk,Dabholkar:1996pc,Dabholkar:1998kv,deBoer:2001wca,Aharony:2007du,Font:2020rsk,Font:2021uyw,Fraiman:2021soq,Cvetic:2021sjm,Fraiman:2021hma,Cvetic:2022uuu,Montero:2022vva,ParraDeFreitas:2022wnz,Fraiman:2022aik,Baykara:2023plc,Aldazabal:2025zht,Baykara:2025lhl,Aldazabal:2026hix} as well as the bottom-up constraints~\cite{Adams:2010zy,Kim:2019vuc,McNamara:2019rup,Kim:2019ths,Cvetic:2020kuw,Montero:2020icj,Hamada:2021bbz,Bedroya:2021fbu,Lee:2022spd,Bedroya:2023tch,Bedroya:2023xue} from the swampland program~\cite{Vafa:2005ui,Brennan:2017rbf,Palti:2019pca,vanBeest:2021lhn,Agmon:2022thq}.
However, compared to the supersymmetric case, the landscape of non-supersymmetric string theory is less understood.

Nevertheless, there are recent developments in the understanding of non-supersymmetric string theory, that is, string theories without spacetime supersymmetry from the beginning~\cite{Kaidi:2020jla,Nakajima:2023zsh,Fraiman:2023cpa,Basile:2023knk,Tachikawa:2024ucm,Saxena:2024eil,Baykara:2024tjr,Angelantonj:2024jtu,Hamada:2024cdd,Funakoshi:2025lxs,Hamada:2025cpe,Basile:2025mnj,Robbins:2025wlm,Fraiman:2025yrx,Leone:2025eht,Ishige:2026ihp,Larotonda:2026hxy,Ishige:2026ylw,Fraiman:2026irf,Honda:2026bvd,Muller:2026rkv}.
For example, for 10d non-supersymmetric heterotic strings, the known list~\cite{Alvarez-Gaume:1986ghj,Dixon:1986iz,Seiberg:1986by,Kawai:1986vd} has been shown to be complete~\cite{Schellekens:1991ct,BoyleSmith:2023xkd,Rayhaun:2023pgc,Hohn:2023auw}.
There is also a proposal~\cite{DeFreitas:2024ztt} to organize the connected components of the moduli space\footnote{By moduli space, we mean the exactly marginal deformations at the tree level. At the loop level, these are lifted in general.}, based on the classification of $c=24$ chiral fermionic CFTs.
The purpose of this paper is to search for further connected components of non-supersymmetric heterotic string theory in 9d.

To our knowledge, four connected components of the moduli space of non-supersymmetric heterotic string theory in 9d are known~\cite{Ginsparg:1986wr,Nakajima:2023zsh,DeFreitas:2024ztt,Fraiman:2025yrx}, as we will review in Sec.~\ref{sec:known-branches}.
In this work, we restrict to internal theories of the product form $V\otimes\mathcal W$, with $V$ a chiral CFT and $\mathcal W$ a $c=3/2$ SCFT.
Combining the classification of $V$ with the known $c=3/2$ SCFTs~\cite{Dixon:1988ac,Cappelli:2002wq,Wendland:2004pp}, we find $25$ new connected components.
One of them is a new family, namely, a branch with a radius as a continuous parameter.
The remaining $24$ are isolated points in the moduli space, except for the dilaton.
By analogy with string islands in the supersymmetric case~\cite{Dabholkar:1998kv,Aldazabal:2025zht,Baykara:2025lhl,Aldazabal:2026hix,DeFreitas:2026mog}, we call these isolated theories \emph{islands}.
We note that all of the new components have tachyons at the tree level.
We do not claim that our classification is exhaustive, but our result shows that the rich structure of the non-supersymmetric heterotic landscape in 9d has not been fully explored yet.

This paper is organized as follows.
In Sec.~\ref{sec:constructions}, we explain our construction.
In Sec.~\ref{sec:connected-components}, we study the resulting connected components and their spectra.
Section~\ref{sec:summary} is devoted to the summary and discussion.
Appendices~\ref{app:q-expansions}, \ref{app:rank-zero-branch}, and \ref{app:wtilde-o-orbifold} contain the technical details.

\section{The \texorpdfstring{$V\otimes\mathcal W$}{V x W} construction}
\label{sec:constructions}
The heterotic string construction in 9d combines the sigma model with target space $\R^{1,8}$ and an internal $\mathcal N=(0,1)$ SCFT with central charge $(c_L,c_R)=(17,3/2)$. 
In this work, we concentrate on a specific class of internal theories.
Namely, we consider internal theories $V\otimes\mathcal W$, where $V$ is a self-dual chiral spin CFT with $c=31/2$ and $\mathcal W$ is an $\mathcal N=(1,1)$ SCFT with $(c_L,c_R)=(3/2,3/2)$:
\begin{align}
    (c_L,c_R)= (17,3/2)= (31/2,0)+(3/2,3/2).
\end{align}
One may think that this is a strong restriction, but it turns out that this class of theories leads to many new theories, as we will see later.
This decomposition allows us to use the classification of the six choices of $V$ in Refs.~\cite{Alvarez-Gaume:1986ghj,Dixon:1986iz,Seiberg:1986by,Kawai:1986vd,BoyleSmith:2023xkd} and the list of the known $\mathcal W$ theories in Refs.~\cite{Dixon:1988ac,Cappelli:2002wq}.

To write the partition function, we combine $V$ with the seven
right-moving spacetime fermions:
\begin{align}
    \mathcal A_V&:=V\otimes\overline{F^7},
    & (c_L,c_R)&=\left(\frac{31}{2},\frac72\right).
    \label{eq:combined-spectator-theory}
\end{align}
Here $F$ denotes a Majorana--Weyl fermion, and the bar means
right-moving chirality.
The torus partition function is
\begin{align}
    Z= \frac{1}{2(\operatorname{Im}\tau)^{7/2}|\eta(\tau)|^{14}}
    \sum_{a,b=0}^{1} (-1)^{a+b}Z^{\mathcal A_V}_{ab}
    \,Z^{\mathcal W}_{ab}.
    \label{eq:T2_partition_function}
\end{align}
Here $\tau$ is the modular parameter of the torus, $\eta(\tau)$ is the Dedekind eta function, and $a,b=0,1$ are the NS or R sector on the spatial and temporal circle, respectively.
We denote the fermion parities of $\mathcal A_V$ and $\mathcal W$ by $P_{\mathcal A_V}$ and $P_{\mathcal W}=(-1)^{F_L+F_R}$ ($F_L$ and $F_R$ are the left- and right-moving fermion numbers), respectively.
With $q=e^{2\pi i\tau}$, we write
\begin{align}
    Z^{\mathcal W}_{ab}(\tau,\bar\tau)
    =
    \operatorname{Tr}_{\mathcal H^{\mathcal W}_a}
    \left[
    (-1)^{b(F_L+F_R)}
    q^{L_0-\frac1{16}}
    \bar q^{\bar L_0-\frac1{16}}
    \right],
\end{align}
where $\mathcal H^{\mathcal W}_a$ is the Hilbert space of $\mathcal W$ in the sector $a$.
The definition of $Z^{\mathcal A_V}_{ab}$ will be described below (see Eq.~\eqref{eq:combined-spectator-blocks}).

\subsection{Chiral CFTs}
Let $\chi_{\mathrm{NS}}^{V,\pm}$ denote the characters of the even and odd NS states of $V$, and let $\chi_{\mathrm R}^V$ be its Ramond character divided by $\sqrt{2}$ in the convention of Ref.~\cite{BoyleSmith:2023xkd}.

We use the convention of Ref.~\cite{Polchinski:1998rq} for the theta functions $\theta_{ab}$.
We define $f_{ab}=(\theta_{ab}/\eta)^{1/2}$ as the partition function of a Majorana--Weyl fermion with the spin structure $(a,b)$.
Then, for an odd number $n$ of Majorana--Weyl fermions, we define
\begin{align}
    O_n&=\frac12\left(f_{00}^n+f_{01}^n\right),
    &V_n&=\frac12\left(f_{00}^n-f_{01}^n\right),
    &S_n&=\frac{f_{10}^n}{\sqrt2}.
\end{align}
These are the NS and R characters of $F^n$.
The characters of $\mathcal A_V$ are then
\begin{align}
    &\chi_{\mathrm{NS}}^{\mathcal A_V,+}
    =\chi_{\mathrm{NS}}^{V,+}\overline{O_7}
      +\chi_{\mathrm{NS}}^{V,-}\overline{V_7},
    &&\chi_{\mathrm{NS}}^{\mathcal A_V,-}
    =\chi_{\mathrm{NS}}^{V,+}\overline{V_7}
      +\chi_{\mathrm{NS}}^{V,-}\overline{O_7},
    &&\chi_{\mathrm R}^{\mathcal A_V,+}
    =\chi_{\mathrm R}^{\mathcal A_V,-}
      =\chi_{\mathrm R}^V\overline{S_7}.
    \label{eq:combined-spectator-ramond}
\end{align}
From these characters, $Z^{\mathcal A_V}_{ab}$ in Eq.~\eqref{eq:T2_partition_function} are obtained as
\begin{align}
    Z^{\mathcal A_V}_{0b}
    &=\chi_{\mathrm{NS}}^{\mathcal A_V,+}
      +(-1)^b\chi_{\mathrm{NS}}^{\mathcal A_V,-},
    & Z^{\mathcal A_V}_{1b}
    &=\chi_{\mathrm R}^{\mathcal A_V,+}
      +(-1)^b\chi_{\mathrm R}^{\mathcal A_V,-}.
    \label{eq:combined-spectator-blocks}
\end{align}
In particular, $Z^{\mathcal A_V}_{11}=0$.
See also Table~\ref{tab:spectator-cfts}.
We denote the affine algebra of type $X_r$ at level $k$ by $X_{r,k}$. The notation ``ext'' in the table denotes the fermionic extension of the affine algebra.
See Ref.~\cite{BoyleSmith:2023xkd} for the details.

\begin{table}[htbp]
    \centering\footnotesize
    \renewcommand{\arraystretch}{1.65}
    \setlength{\tabcolsep}{2.5pt}
    \begin{tabular*}{\textwidth}{@{\extracolsep{\fill}}l c c c@{}}
        \toprule
        $\mathcal A_V=V\otimes\overline{F^7}$ & Sector & $\chi^{\mathcal A_V,+}$ & $\chi^{\mathcal A_V,-}$ \\
        \midrule
        \multirow{2}{*}{$F^{31}\otimes\overline{F^7}$}
        & NS & $O_{31}\overline{O_7}+V_{31}\overline{V_7}$
             & $O_{31}\overline{V_7}+V_{31}\overline{O_7}$ \\
        & R & $S_{31}\overline{S_7}$ & $S_{31}\overline{S_7}$ \\
        \cmidrule(lr){1-4}
        \multirow{2}{*}{$E_{8,1}\otimes F^{15}\otimes\overline{F^7}$}
        & NS & $\chi^{E_{8,1}}_1(O_{15}\overline{O_7}+V_{15}\overline{V_7})$
             & $\chi^{E_{8,1}}_1(O_{15}\overline{V_7}+V_{15}\overline{O_7})$ \\
        & R & $\chi^{E_{8,1}}_1S_{15}\overline{S_7}$
            & $\chi^{E_{8,1}}_1S_{15}\overline{S_7}$ \\
        \cmidrule(lr){1-4}
        \multirow{2}{*}{$D_{12,1}^{\rm ext}\otimes F^7\otimes\overline{F^7}$}
        & NS & $\begin{aligned}
                   &O_{24}(O_7\overline{O_7}+V_7\overline{V_7})\\
                   &{}+S_{24}(V_7\overline{O_7}+O_7\overline{V_7})
                \end{aligned}$
             & $\begin{aligned}
                   &O_{24}(O_7\overline{V_7}+V_7\overline{O_7})\\
                   &{}+S_{24}(V_7\overline{V_7}+O_7\overline{O_7})
                \end{aligned}$ \\
        & R & $(V_{24}+C_{24})S_7\overline{S_7}$
            & $(V_{24}+C_{24})S_7\overline{S_7}$ \\
        \cmidrule(lr){1-4}
        \multirow{2}{*}{$(E_{7,1}^{\otimes2})^{\rm ext}\otimes F^3\otimes\overline{F^7}$}
        & NS & $\begin{aligned}
                   &e_0^2(O_3\overline{O_7}+V_3\overline{V_7})\\
                   &{}+e_{56}^2(V_3\overline{O_7}+O_3\overline{V_7})
                \end{aligned}$
             & $\begin{aligned}
                   &e_0^2(O_3\overline{V_7}+V_3\overline{O_7})\\
                   &{}+e_{56}^2(V_3\overline{V_7}+O_3\overline{O_7})
                \end{aligned}$ \\
        & R & $2e_0e_{56}S_3\overline{S_7}$
            & $2e_0e_{56}S_3\overline{S_7}$ \\
        \cmidrule(lr){1-4}
        \multirow{2}{*}{$A_{15,1}^{\rm ext}\otimes F\otimes\overline{F^7}$}
        & NS & $\begin{aligned}
                   &(a_0+a_8)(O_1\overline{O_7}+V_1\overline{V_7})\\
                   &{}+(a_4+a_{12})(V_1\overline{O_7}+O_1\overline{V_7})
                \end{aligned}$
             & $\begin{aligned}
                   &(a_0+a_8)(O_1\overline{V_7}+V_1\overline{O_7})\\
                   &{}+(a_4+a_{12})(V_1\overline{V_7}+O_1\overline{O_7})
                \end{aligned}$ \\
        & R & $(a_2+a_6+a_{10}+a_{14})S_1\overline{S_7}$
            & $(a_2+a_6+a_{10}+a_{14})S_1\overline{S_7}$ \\
        \cmidrule(lr){1-4}
        \multirow{2}{*}{$E_{8,2}^{\rm ext}\otimes\overline{F^7}$}
        & NS & $\chi^{E_{8,2}}_1\overline{O_7}+\chi^{E_{8,2}}_{3875}\overline{V_7}$
             & $\chi^{E_{8,2}}_1\overline{V_7}+\chi^{E_{8,2}}_{3875}\overline{O_7}$ \\
        & R & $\chi^{E_{8,2}}_{248}\overline{S_7}$
            & $\chi^{E_{8,2}}_{248}\overline{S_7}$ \\
        \bottomrule
    \end{tabular*}
    \caption{NS/R characters of $\mathcal A_V=V\otimes\overline{F^7}$ with $(c_L,c_R)=(31/2,7/2)$. The superscript $\pm$ is the eigenvalue of the fermion
    parity $P_{\mathcal A_V}$.
    The two R entries describe distinct parity eigenspaces with equal characters.
    The characters of $E_{8,1}$ and $E_{8,2}$ are denoted by $\chi^{E_{8,k}}_{d}$, where $d$ is the dimension of the highest-weight representation.
    We use $e_0,e_{56}$ for the $E_{7,1}$ characters and
    $a_r$ for the $A_{15,1}$ character of $\Lambda_r$.
    The symbols $O_{24},V_{24},S_{24},C_{24}$ denote the $D_{12}$ characters.}
    \label{tab:spectator-cfts}
\end{table}

\subsection{\texorpdfstring{$c=3/2$}{c=3/2} SCFTs}
\label{sec:scft-c32}
Ref.~\cite{Dixon:1988ac} found five continuous families and six isolated $\mathcal N=(1,1)$ SCFTs.
We introduce these branches in this subsection.
We use the convention of Ref.~\cite{Dixon:1988ac}.
The building blocks of the compact boson with a half shift along the spatial and temporal cycles are
\begin{equation}\label{eq:scft-circle-lattice}
    \begin{aligned}
    \Gamma_{uv}(r)
    &=\frac{1}{|\eta|^2}\sum_{m,n\in\mathbb Z}(-1)^{mv}
      q^{p_L^2/2}\bar q^{p_R^2/2},
      & u,v&\in\{0,1\},\\
    p_L&=\frac{m}{2r}+\left(n+\frac u2\right)r,
      &p_R&=\frac{m}{2r}-\left(n+\frac u2\right)r,
    \end{aligned}
\end{equation}
where $m, n$ are the KK and winding numbers, $u$ introduces a half-integer winding, and $v$ introduces a phase $(-1)$ for odd KK modes.  
Using this convention, we can write down $Z_{ab}^{\mathcal W}$ for various branches.

Let us start from the circle branch ${\mathcal W_{\mathrm{circ}}}$, which consists of the compact boson, $X$, with radius $r$ and a Majorana fermion $(\psi,{\bar\psi})$.
The partition function is
\begin{align}
    Z^{\mathcal W_{\mathrm{circ}}}_{ab}
    =C_{ab}(r)
    :=|f_{ab}|^2\Gamma_{00}(r).
\end{align}

The super-affine branch, ${\mathcal W_{\mathrm{sa}}}$, is defined as the orbifold~\cite{Dixon:1985jw,Dixon:1986jc} of the circle branch by the half shift $X\to X+\pi r$ and $(-1)^{F_s}$.
Here $(-1)^{F_s}$ acts as $+1$ on the NS-sector states and as $-1$ on the R-sector states.
In this case, we get
\begin{align}\label{eq:scft-superaffine}
    Z^{\mathcal W_{\mathrm{sa}}}_{ab}
    =A_{ab}(r)
    :=\frac{|f_{ab}|^2}{2}
       \sum_{u,v=0}^1(-1)^{av+bu+uv}\Gamma_{uv}(r).
\end{align}
Note that the radius $r=1$ corresponds to the three-free-fermion point ($\psi^{1,2,3}$ and ${\bar\psi^{1,2,3}}$ with $\psi=\psi^1,\,{\bar\psi}={\bar\psi}^1$) possessing $SO(3)^2$ symmetry, where $A_{ab}(1)=|f_{ab}|^6$.
The quantum $\mathbb{Z}_2$ symmetry is $\psi^{2,3}\to-\psi^{2,3}$ and ${\bar\psi^{2,3}}\to-{\bar\psi^{2,3}}$.

Similarly, the orbifold branch, ${\mathcal W_{\mathrm{orb}}}$, is obtained by the reflection $(X,\psi,\bar\psi)\mapsto(-X,-\psi,-\bar\psi)$ of the circle branch, and we have
\begin{equation}
    \begin{aligned}
    Z^{\mathcal W_{\mathrm{orb}}\,(\otimes\operatorname{Arf})}_{ab}
    &=
    \begin{cases}
        \frac{1}{2}(C_{ab}+M_{ab}) & (a,b)=(0,0),(0,1),(1,0),\\
        \pm3 & (a,b)=(1,1),
    \end{cases}\\
    M_{ab}&=|f_{ab}|^2\left(|f_{00}|^4+|f_{01}|^4+|f_{10}|^4-|f_{ab}|^4\right).
    \end{aligned}
\end{equation}
Notice that we have the freedom to stack the Arf theory~\cite{Karch:2019lnn}, which multiplies $Z_{11}$ by $-1$.
This exchanges $\mathcal W_{\mathrm{orb}}$ with $\mathcal W_{\mathrm{orb}}\otimes\operatorname{Arf}$, called orbifold prime in Ref.~\cite{Dixon:1988ac}.
The plus/minus sign in $Z_{11}$ corresponds to this choice.

The super-orbifold branch is also obtained by orbifolding the super-affine branch by the same reflection.
What is important for us is that the super-orbifold branch is continuously connected to the circle branch, as argued in Ref.~\cite{Dixon:1988ac}.\footnote{The argument is analogous to that of $c=1$ CFT~\cite{Ginsparg:1987eb,Dijkgraaf:1987vp}.
The starting point is the three-free-fermion point, where the relation between the compact boson and the fermion is $e^{iX_L}\sim \psi^2+i\psi^3$ (similar for $X_R$, where $X(z,{\bar z})=\frac12\left(X_L(z)+X_R({\bar z})\right)$).
Thanks to the $SO(3)$ symmetry, $\pi$ rotation around the $1$-axis is conjugate to the $\pi$ rotation around the $2$-axis.
The former gives the half shift of $X$ and $\psi^{2,3}\to-\psi^{2,3}$, corresponding to the circle branch.
The latter gives $X\to -X$ and $\psi\to-\psi$, corresponding to the super-orbifold branch.
}
Ref.~\cite{Dixon:1988ac} also argued that the other branches are connected at multicritical points, based on the partition functions summed over the spin structures.
However, Ref.~\cite{Wendland:2004pp} pointed out that, once the partition functions are compared for each spin structure separately (which is relevant for us, see Eq.~\eqref{eq:T2_partition_function}), circle and super-orbifold branches are the only connected ones.

Furthermore, there are isolated theories (no exactly marginal operators), denoted by $\mathcal W_T$, $\mathcal W_O$, $\mathcal W_I$, and $\mathcal W_{\widetilde O}$.
The first three are found in Ref.~\cite{Dixon:1988ac}, while the last one is found as a modular invariant in Ref.~\cite{Cappelli:2002wq}.\footnote{The other modular invariants for the tetrahedral chiral algebra in Ref.~\cite{Cappelli:2002wq} do not seem to correspond to new theories.}
For the isolated theories, we orbifold the three-free-fermion point (${\mathcal W_{\mathrm{sa}}}$ at radius one) by $A_4,S_4,A_5\subset SO(3)$, acting diagonally on the left- and right-moving fermions.
The explicit construction of $\mathcal W_{\widetilde O}$ by the $S_4$ orbifold of three free fermions seems missing in the literature, so we provide it in Appendix~\ref{app:wtilde-o-orbifold}.
The $\widetilde O$ theory arises from the fact that $S_4$ action on the NS sector does not determine the action on the R sector uniquely due to $(-1)^{F_s}$ symmetry~\cite{Intriligator:1990ua}.
The ambiguity is given by $\Hom(S_4,\mathbb{Z}_2)=H^1(S_4,\mathbb Z_2)\simeq\mathbb{Z}_2$.
There are no ambiguities of this kind for $A_4$ and $A_5$.
The resulting partition functions are given by
\begin{align}
    Z^{\mathcal W_T\,(\otimes\operatorname{Arf})}_{ab}
    &=\begin{cases}
      \frac12\bigl[C_{ab}(1)-A_{ab}(1)+2A_{ab}(3)\bigr]
        &(a,b)=(0,0),(0,1),(1,0),\\[1mm]
      \pm1 &(a,b)=(1,1),
    \end{cases}
    \label{eq:scft-tetrahedral-closed}\displaybreak[0]\\[3mm]
    Z^{\mathcal W_O\,(\otimes\operatorname{Arf})}_{ab}
    &=\begin{cases}
      \frac12\bigl[C_{ab}(1)-A_{ab}(1)+C_{ab}(2)+A_{ab}(3)\bigr]
        &(a,b)=(0,0),(0,1),(1,0),\\[1mm]
      \pm2 &(a,b)=(1,1),
    \end{cases}
    \label{eq:scft-octahedral-closed}\displaybreak[0]\\[3mm]
    Z^{\mathcal W_I\,(\otimes\operatorname{Arf})}_{ab}
    &=\begin{cases}
      \frac12\bigl[C_{ab}(1)-A_{ab}(1)+A_{ab}(3)+A_{ab}(5)\bigr]
        &(a,b)=(0,0),(0,1),(1,0),\\[1mm]
      \pm1 &(a,b)=(1,1),
    \end{cases}
    \label{eq:scft-icosahedral-closed}\displaybreak[0]\\[3mm]
    Z^{\mathcal W_{\widetilde O}\,(\otimes\operatorname{Arf})}_{ab}
    &=\begin{cases}
      \frac12\bigl[C_{ab}(1)-A_{ab}(1)+A_{ab}(2)+A_{ab}(3)\bigr]
        &(a,b)=(0,0),(0,1),(1,0),\\[1mm]
      \mp1 &(a,b)=(1,1).
    \end{cases}
    \label{eq:scft-octahedral-twisted-closed}
\end{align}
As in the orbifold branch, stacking with the Arf theory flips the sign of $Z_{11}$, corresponding to the plus/minus sign in Eqs.~\eqref{eq:scft-tetrahedral-closed}, \eqref{eq:scft-octahedral-closed}, \eqref{eq:scft-icosahedral-closed}, and \eqref{eq:scft-octahedral-twisted-closed}.\footnote{Our $\mathcal W_{\widetilde O}$ and $\mathcal W_{\widetilde O}\otimes\operatorname{Arf}$
correspond to $\widetilde O'$ and $\widetilde O$ in Ref.~\cite{Cappelli:2002wq}, respectively.}

\begin{figure}[htbp]
    \centering
    \begin{tikzpicture}[
        theory/.style={draw=black!60, fill=white, rounded corners=2pt,
            line width=0.6pt, align=center, text width=4.1cm,
            minimum height=1.9cm, inner sep=5pt, font=\small},
        parent/.style={theory, draw=blue!55!black, fill=blue!4,
            text width=5.3cm, minimum height=2.1cm},
        leaf/.style={theory, text width=3.2cm},
        quotient/.style={-{Stealth[length=2.4mm]}, line width=0.8pt,
            draw=black!75},
        operation/.style={fill=white, inner sep=3pt, align=center,
            font=\footnotesize}
    ]
        \node[parent] (free) at (0,0) {
            \textbf{Three free fermions}\\[2pt]
            $\mathcal W_{\mathrm{sa}}(1)$\\[2pt]
            $\psi^{1,2,3},\qquad\bar\psi^{1,2,3}$
        };

        \node[theory] (circle) at (-2.4,3.8) {
            \textbf{Circle}\\[4pt]
            $\mathcal W_{\mathrm{circ}}(1)$
        };
        \node[theory] (orbifold) at (2.4,3.8) {
            \textbf{Orbifold}\\[4pt]
            $\mathcal W_{\mathrm{orb}}(1)\,(\otimes\operatorname{Arf})$
        };

        \node[leaf] (tetra) at (-5.7,-3.8) {
            \textbf{Tetrahedral}\\[4pt]
            $\mathcal W_T\,(\otimes\operatorname{Arf})$
        };
        \node[leaf] (octa) at (-1.9,-3.8) {
            \textbf{Octahedral}\\[4pt]
            $\mathcal W_O\,(\otimes\operatorname{Arf})$
        };
        \node[leaf] (otilde) at (1.9,-3.8) {
            \textbf{Twisted}\\
            \textbf{octahedral}\\[4pt]
            $\mathcal W_{\widetilde O}\,(\otimes\operatorname{Arf})$
        };
        \node[leaf] (icosa) at (5.7,-3.8) {
            \textbf{Icosahedral}\\[4pt]
            $\mathcal W_I\,(\otimes\operatorname{Arf})$
        };

        \draw[quotient] (free.north west) --
            node[operation, midway] {$\mathbb Z_2$}
            (circle.south);
        \draw[quotient] (free.north east) --
            node[operation, midway] {$\mathbb Z_2\times\mathbb Z_2$}
            (orbifold.south);
        \draw[quotient] (free.south west) --
            node[operation, midway] {$\Alt_4$}
            (tetra.north);
        \draw[quotient] ($(free.south)+(-1.0,0)$) --
            node[operation, midway] {$\Sym_4$}
            (octa.north);
        \draw[quotient] ($(free.south)+(1.0,0)$) --
            node[operation, midway] {$\Sym_4$ with $(-1)^{F_s}$}
            (otilde.north);
        \draw[quotient] (free.south east) --
            node[operation, midway] {$\Alt_5$}
            (icosa.north);
    \end{tikzpicture}
    \caption{
    Orbifold constructions of the known $c_L=c_R=3/2$ SCFTs from the
    three-free-fermion point.
    Arrows from the free-fermion theory denote gauging by the finite subgroups of the diagonal $SO(3)$.
    For $\mathcal W_{\widetilde O}$, the odd elements of $\Sym_4$ are accompanied by $(-1)^{F_s}$, see Appendix~\ref{app:wtilde-o-orbifold}.
    }
    \label{fig:scft-orbifold-web}
\end{figure}
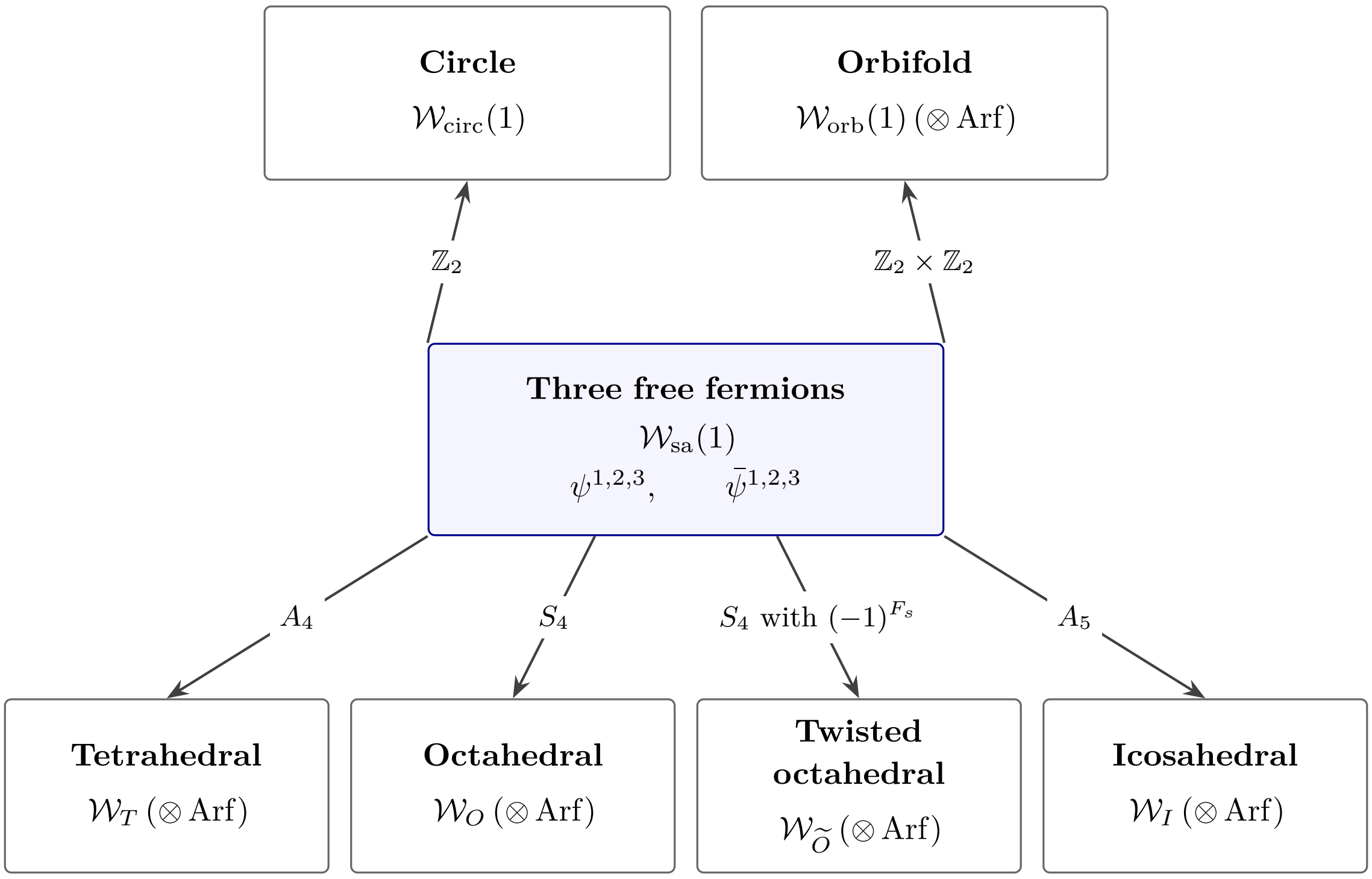

The branches reviewed above are summarized in Table~\ref{tab:scft-spin-blocks}, and their relation to the three-free-fermion point is shown in Figure~\ref{fig:scft-orbifold-web}.
The super-orbifold branch is not shown in the figure and table because it is connected to the circle branch.

\begin{table}[htbp]
    \centering
    \small
    \renewcommand{\arraystretch}{1.5}
    \setlength{\tabcolsep}{4pt}
    \begin{tabular}{c l c c c}
        \toprule
        $\mathcal W$ & Theory & \shortstack{$Z^{\mathcal W}_{ab}$ for\\$(a,b)=(0,0),(0,1),(1,0)$}
        & $Z^{\mathcal W}_{11}$ & Modulus \\
        \midrule
        $\mathcal W_{\mathrm{circ}}$ & Circle & $C_{ab}$ & $0$ & radius \\
        $\mathcal W_{\mathrm{sa}}$ & Super-affine & $A_{ab}$ & $0$ & radius \\
        $\mathcal W_{\mathrm{orb}}\,(\otimes\operatorname{Arf})$ & Orbifold
        & $\tfrac12\bigl(C_{ab}+M_{ab}\bigr)$ & $\pm3$ & radius \\
        $\mathcal W_T\,(\otimes\operatorname{Arf})$ & $T$ ($\Alt_4$)
        & Eq.~\eqref{eq:scft-tetrahedral-closed}
        & $\pm1$ & --- \\
        $\mathcal W_O\,(\otimes\operatorname{Arf})$ & $O$ ($\Sym_4$)
        & Eq.~\eqref{eq:scft-octahedral-closed}
        & $\pm2$ & --- \\
        $\mathcal W_I\,(\otimes\operatorname{Arf})$ & $I$ ($\Alt_5$)
        & Eq.~\eqref{eq:scft-icosahedral-closed}
        & $\pm1$ & --- \\
        $\mathcal W_{\widetilde O}\,(\otimes\operatorname{Arf})$ & $\widetilde O$ ($\Sym_4$)
        & Eq.~\eqref{eq:scft-octahedral-twisted-closed}
        & $\mp1$ & --- \\
        \bottomrule
    \end{tabular}
    \caption{
    Partition functions of known non-chiral $c_L=c_R=3/2$ SCFTs, obtained from Refs.~\cite{Dixon:1988ac,Cappelli:2002wq}.
    The notation $\mathcal W\,(\otimes\operatorname{Arf})$ lists
    $\mathcal W$ and $\mathcal W\otimes\operatorname{Arf}$ together
    in one row, with the upper and lower signs of $Z_{11}^{\mathcal W}$
    corresponding to these two theories, respectively.
    }
    \label{tab:scft-spin-blocks}
\end{table}

\section{Connected components of the moduli space}
\label{sec:connected-components}
Based on the construction in the previous section, we study what kinds of branches appear.
We find that there are both known and previously unknown connected components.

\subsection{Known components}
\label{sec:known-branches}

We label the four known branches by the genera of the associated
$c=24$ chiral fermionic CFTs obtained at factorization points after further
compactification to two dimensions, following Refs.~\cite{Hohn:2023auw,Rayhaun:2023pgc,DeFreitas:2024ztt}.
Maximal gauge enhancements in the three branches
$\mathcal{B}_{\mathrm{IIa}}$, $\mathcal{B}_{\mathrm{IIb}}$, and
$\mathcal{B}_{\mathrm{III}}$ were studied in Ref.~\cite{Fraiman:2025yrx}.

\begin{itemize}
\item \textbf{Genus $\mathcal{A}_{\mathrm{I}}$}
This branch contains the circle compactifications of the 10d non-\hspace{0pt}supersymmetric heterotic strings with rank-16 gauge groups~\cite{Itoyama:1986ei,Ginsparg:1986wr}.
On the circle-compactification locus, the rank of the gauge group is 18 in 9d including the graviphoton.\footnote{Here, we define the graviphoton as the gauge boson where the spacetime index comes from the left-moving oscillator.}
The 9d and 8d one-loop vacuum energies are computed in Refs.~\cite{Itoyama:2019yst,Itoyama:2020ifw,Fraiman:2023cpa}, and in Ref.~\cite{Honda:2026bvd}, respectively.
In terms of Eq.~\eqref{eq:T2_partition_function}, this branch is realized by
\begin{align}
    V:\text{other than }E_{8,2}^{\rm ext},\quad
    \mathcal W=\mathcal W_{\mathrm{circ}},\mathcal W_{\mathrm{sa}}, \mathcal W_{\mathrm{orb}}\,(\otimes\operatorname{Arf}).
\end{align}

\item \textbf{Genus $\mathcal{B}_{\mathrm{IIa}}$}
This branch is realized by a Scherk--Schwarz compactification of the 10d non-supersymmetric $E_8$ string~\cite{Kawai:1986vd}, corresponding to
\begin{align}
    V=E_{8,2}^{\rm ext},\quad
    \mathcal W=\mathcal W_{\mathrm{sa}},
\end{align}
in terms of Eq.~\eqref{eq:T2_partition_function}.

\item \textbf{Genus $\mathcal{B}_{\mathrm{IIb}}$}
This branch contains the non-supersymmetric version~\cite{Nakajima:2023zsh} of the CHL string~\cite{Chaudhuri:1995fk,Chaudhuri:1995bf} and can also be
constructed by a $\mathbb{Z}_2$ orbifold of the $O(16)\times O(16)$ string~\cite{Alvarez-Gaume:1986ghj,Dixon:1986iz}
on a circle, combining exchange of the two gauge factors with a half shift.
This branch is not realized by the type~\eqref{eq:T2_partition_function} construction, but it is realized by a $\mathbb{Z}_2$ orbifold of the $E_{8,2}^{\rm ext}\otimes \mathcal W_{\mathrm{circ}}$ theory~\cite{Nakajima:2023zsh,Saxena:2024eil}.

\item \textbf{Genus $\mathcal{B}_{\mathrm{III}}$}
This branch is obtained by an ordinary circle compactification of the 10d non-supersymmetric $E_8$ string.
Another realization is a $\mathbb{Z}_2$ orbifold of the supersymmetric heterotic string, and the maximal gauge enhancement of this genus is studied in Refs.~\cite{Hamada:2024cdd,Hamada:2025cpe}.
In terms of Eq.~\eqref{eq:T2_partition_function}, this branch corresponds to
\begin{align}
    V=E_{8,2}^{\rm ext},\quad
    \mathcal W=\mathcal W_{\mathrm{circ}}.
\end{align}
\end{itemize}

\subsection{Components realized by \texorpdfstring{$V\otimes\mathcal W$}{V x W}}
\label{sec:type-classification}

In Table~\ref{tab:product-genera}, we summarize the connected components of the heterotic string in 9d realized by the type~\eqref{eq:T2_partition_function} construction.

\begin{table}[htbp]
    \centering
    \small
    \renewcommand{\arraystretch}{1.6}
    \setlength{\tabcolsep}{3pt}
    \begin{tabular}{@{}l *{7}{c}@{}}
        \toprule
        $V\backslash\mathcal W$
        & $\mathcal W_{\mathrm{circ}}$
        & $\mathcal W_{\mathrm{sa}}$
        & $\mathcal W_{\mathrm{orb}}$
        & $\mathcal W_T$
        & $\mathcal W_O$
        & $\mathcal W_I$
        & $\mathcal W_{\widetilde O}$ \\
        \midrule
        $F^{31}$
        & $\mathcal A_{\mathrm I}$ & $\mathcal A_{\mathrm I}$
        & $\mathcal A_{\mathrm I}$
        & $\iso{T}{F}$ & $\iso{O}{F}$ & $\iso{I}{F}$ & $\iso{\widetilde O}{F}$ \\
        $E_{8,1}\otimes F^{15}$
        & $\mathcal A_{\mathrm I}$ & $\mathcal A_{\mathrm I}$
        & $\mathcal A_{\mathrm I}$
        & $\iso{T}{E_8}$ & $\iso{O}{E_8}$ & $\iso{I}{E_8}$ & $\iso{\widetilde O}{E_8}$ \\
        $D_{12,1}^{\rm ext}\otimes F^7$
        & $\mathcal A_{\mathrm I}$ & $\mathcal A_{\mathrm I}$
        & $\mathcal A_{\mathrm I}$
        & $\iso{T}{D_{12}}$ & $\iso{O}{D_{12}}$ & $\iso{I}{D_{12}}$ & $\iso{\widetilde O}{D_{12}}$ \\
        $(E_{7,1}^{\otimes2})^{\rm ext}\otimes F^3$
        & $\mathcal A_{\mathrm I}$ & $\mathcal A_{\mathrm I}$
        & $\mathcal A_{\mathrm I}$
        & $\iso{T}{E_7^2}$ & $\iso{O}{E_7^2}$ & $\iso{I}{E_7^2}$ & $\iso{\widetilde O}{E_7^2}$ \\
        $A_{15,1}^{\rm ext}\otimes F$
        & $\mathcal A_{\mathrm I}$ & $\mathcal A_{\mathrm I}$
        & $\mathcal A_{\mathrm I}$
        & $\iso{T}{A_{15}}$ & $\iso{O}{A_{15}}$ & $\iso{I}{A_{15}}$ & $\iso{\widetilde O}{A_{15}}$ \\
        \midrule
        $E_{8,2}^{\rm ext}$
        & $\mathcal B_{\mathrm{III}}$ & $\mathcal B_{\mathrm{IIa}}$
        & $\orbbranch$
        & $\iso{T}{E_{8,2}}$ & $\iso{O}{E_{8,2}}$ & $\iso{I}{E_{8,2}}$ & $\iso{\widetilde O}{E_{8,2}}$ \\
        \bottomrule
    \end{tabular}
    \caption{
    Connected components constructed from the six choices of $V$ in
    Table~\ref{tab:spectator-cfts} and the SCFTs in
    Table~\ref{tab:scft-spin-blocks}, with the GSO projection
    in Eq.~\eqref{eq:T2_partition_function}.
    The columns $\mathcal W_{\mathrm{orb}}$, $\mathcal W_T$, $\mathcal W_O$,
    $\mathcal W_I$, and $\mathcal W_{\widetilde O}$ also include their Arf partners
    $\mathcal W\otimes\operatorname{Arf}$.
    The isolated theory $V\otimes\mathcal W_K$ with $K=T,O,I,\widetilde O$ is denoted by $\iso{K}{V}$.
    The branch $E_{8,2}^{\rm ext}\otimes\mathcal W_{\mathrm{orb}}$ is denoted by $\orbbranch$.
    }
    \label{tab:product-genera}
\end{table}

We can see that many of the entries fall into the known branch $\mathcal{A}_{\mathrm{I}}$.
This is consistent with the known fact that the 10d non-supersymmetric heterotic strings other than the $E_8$ string go to this branch after $S^1$ compactification.
The columns of $\mathcal{W}_{\mathrm{sa}}$ and $\mathcal{W}_{\mathrm{orb}}$ can be understood in the following way.
\begin{enumerate}
    \item We start from $V\otimes\mathcal{W}_{\mathrm{circ}}$.
    We consider $SO(2)$ rotating $F^2$, where one of $F$ is from $V$ and the other is from $\mathcal{W}_{\mathrm{circ}}$.
    The holonomy corresponding to $2\pi$ rotation of this $SO(2)$ is realized by adding a Wilson line, which is nothing but $(-1)^{F_s}$.
    Since we have the identity,
    \begin{align}
        \text{(radius $r$, holonomy $g$)}=\text{(radius $2r$ gauged by $X\to X+2\pi r$ and $g$)},
    \end{align}
    and the Wilson line can be continuously turned on, the definition of the super-affine branch above Eq.~\eqref{eq:scft-superaffine} indicates that it is connected to the circle branch in the presence of $F$ in $V$.
    \item We further gauge the theory by reflection $(X,\psi,\bar\psi)\mapsto(-X,-\psi,-\bar\psi)$.
    By this procedure, $\mathcal{W}_{\mathrm{circ}}$ becomes $\mathcal{W}_{\mathrm{orb}}$, and $\mathcal{W}_{\mathrm{sa}}$ becomes the super-orbifold branch.
    The Wilson line in step 1 survives this gauging (both the left- and right-moving operators are odd under the reflection), and hence the orbifold branch is connected to the super-orbifold branch. 
    \item As shown in Ref.~\cite{Dixon:1988ac} (see also Ref.~\cite{Wendland:2004pp}), the super-orbifold branch is connected to the circle branch.
    Therefore, the orbifold branch is connected to the circle branch.
    This argument is valid for all $V$ but $E_{8,2}^{\rm ext}$.
  \end{enumerate}
Because the rank of the gauge group is reduced in the orbifold branch, the argument above shows that the rank is not invariant under continuous deformations, in contrast to the supersymmetric case.
This observation is consistent with Ref.~\cite{Acharya:2022shu}, where the 7d non-supersymmetric heterotic string is studied.
Moreover, we find that the connected component $\mathcal{A}_{\mathrm I}$ contains a branch where the rank of the gauge group is zero, as detailed in Appendix~\ref{app:rank-zero-branch}.

In addition to the known branches, we find 25 new connected components of the heterotic string in 9d.
Twenty-four of them are the isolated polyhedral theories $\iso{T}{V},\iso{O}{V},\iso{I}{V},\iso{\widetilde O}{V}$ for the 6 choices of $V$.
The last one, $\orbbranch$, forms its own branch, which is disconnected from the known branches.
Since $V\otimes\operatorname{Arf}\cong V$ for all six $V$~\cite{BoyleSmith:2023xkd}, Arf stacking gives equivalent heterotic theories, and therefore the Arf partners are not listed separately in the table.

In the following, we study the low-lying spectrum of the new connected components.
To this end, we first clarify which states survive the GSO projection.
With $Z^{\mathcal W,\pm}_{\mathrm{NS}}=\tfrac12(Z^{\mathcal W}_{00}\pm Z^{\mathcal W}_{01})$ the traces over the NS states of $\mathcal W$ with $P_{\mathcal W}=\pm1$, the NS and R sectors of Eq.~\eqref{eq:T2_partition_function} read
\begin{align}
    \frac12\sum_{b}(-1)^{b}Z^{\mathcal A_V}_{0b}Z^{\mathcal W}_{0b}
    &=\chi^{\mathcal A_V,+}_{\mathrm{NS}}\,Z^{\mathcal W,-}_{\mathrm{NS}}
    +\chi^{\mathcal A_V,-}_{\mathrm{NS}}\,Z^{\mathcal W,+}_{\mathrm{NS}},
    \label{eq:gso-ns-sector}\\
    \frac12\sum_{b}(-1)^{1+b}Z^{\mathcal A_V}_{1b}Z^{\mathcal W}_{1b}
    &=-\chi^V_{\mathrm R}\overline{S_7}\,Z^{\mathcal W}_{10},
    \label{eq:gso-r-sector}
\end{align}
where we used Eqs.~\eqref{eq:combined-spectator-ramond} and \eqref{eq:combined-spectator-blocks}.
We observe that only the following NS-sector states survive the GSO projection:
\begin{align}
    ({\mathcal A_V}: \text{NS} +, \mathcal{W}: \text{NS} -),\quad
    ({\mathcal A_V}: \text{NS} -, \mathcal{W}: \text{NS} +).
\end{align}
We refer to them as the $(+,-)$ and $(-,+)$ sectors, where the signs are the eigenvalues of $P_{\mathcal A_V}$ and $P_{\mathcal W}$, respectively.

\subsection{Spectrum of the islands}
\label{sec:tachyons-massless}
We now study the spectrum of the new isolated theories.
A state of total weights $(h,\bar h)$ has the mass level
\begin{align}
    M^2\propto h-1=\bar h-\tfrac12.
\end{align}
Bosonic states come from the NS sector with the projection in Eq.~\eqref{eq:gso-ns-sector}, where we set $\mathcal W=\mathcal W_K$.
The small-$q$ expansions of the character are listed in Table~\ref{tab:w-ns-states} (see also Appendix~\ref{app:q-expansions}), from which we can read off the low-lying spectrum.
Then, for $K=T$, the tachyon states are
\begin{align}
    &(-,+): (h,\bar{h})=\left(\frac{1}{2},0\right), \left(\frac{1}{2}+\frac{1}{18},\frac{1}{18}\right),\left(\frac{1}{2}+\frac{1}{8},\frac{1}{8}\right),\left(\frac{1}{2}+\frac{2}{9},\frac{2}{9}\right),\\
    &
    (+,-):
    (h,\bar{h})=\left(\frac{5}{9},\frac{1}{18}\right),
    \left(\frac{5}{8},\frac{1}{8}\right),
    \left(\frac{13}{18},\frac{2}{9}\right).
\end{align}

\begin{table}[htbp]
    \centering
    \footnotesize
    \renewcommand{\arraystretch}{1.15}
    \begin{minipage}[t]{0.56\textwidth}
    \centering
    \setlength{\tabcolsep}{4pt}
    \begin{tabular}[t]{@{}l l l@{}}
        \toprule
        & \multicolumn{2}{c@{}}{$q^{31/48}\bar q^{7/48}\chi_{\mathrm{NS}}^{\mathcal A_V,\pm}$} \\
        \cmidrule{2-3}
        $V$ & $+$ & $-$ \\
        \midrule
        $F^{31}$ & $1+\cdots$ & $7\,\bar q^{1/2}+31\,q^{1/2}+3255\,q\bar q^{1/2}+\cdots$ \\
        $E_{8,1}\otimes F^{15}$ & $1+\cdots$ & $7\,\bar q^{1/2}+15\,q^{1/2}+2471\,q\bar q^{1/2}+\cdots$ \\
        $D_{12,1}^{\rm ext}\otimes F^7$ & $1+\cdots$ & $7\,\bar q^{1/2}+7\,q^{1/2}+2079\,q\bar q^{1/2}+\cdots$ \\
        $(E_{7,1}^{\otimes2})^{\rm ext}\otimes F^3$ & $1+\cdots$ & $7\,\bar q^{1/2}+3\,q^{1/2}+1883\,q\bar q^{1/2}+\cdots$ \\
        $A_{15,1}^{\rm ext}\otimes F$ & $1+\cdots$ & $7\,\bar q^{1/2}+q^{1/2}+1785\,q\bar q^{1/2}+\cdots$ \\
        $E_{8,2}^{\rm ext}$ & $1+\cdots$ & $7\,\bar q^{1/2}+1736\,q\bar q^{1/2}+\cdots$ \\
        \bottomrule
    \end{tabular}
    \end{minipage}\hfill
    \begin{minipage}[t]{0.42\textwidth}
    \centering
    \begin{tabular}[t]{@{}c l l@{}}
        \toprule
        ${\mathcal W_K}$ & $(q\bar q)^{1/16}Z^{\mathcal W_K,+}_{\mathrm{NS}}$ & $(q\bar q)^{1/16}Z^{\mathcal W_K,-}_{\mathrm{NS}}$ \\
        \midrule
        $T$ & $1$ & --- \\
            & $2(q\bar q)^{1/18}$ & $2\bigl(q^{5/9}\bar q^{1/18}+\mathrm{c.c.}\bigr)$ \\
            & $(q\bar q)^{1/8}$ & $\bigl(q^{5/8}\bar q^{1/8}+\mathrm{c.c.}\bigr)$ \\
            & $2(q\bar q)^{2/9}$ & $2\bigl(q^{13/18}\bar q^{2/9}+\mathrm{c.c.}\bigr)$ \\
            & $(q\bar q)^{1/2}$ & $\bigl(q\,\bar q^{1/2}+\mathrm{c.c.}\bigr)$ \\
        \midrule
        $O$ & $1$ & --- \\
            & $(q\bar q)^{1/32}$ & $\bigl(q^{17/32}\bar q^{1/32}+\mathrm{c.c.}\bigr)$ \\
            & $(q\bar q)^{1/18}$ & $\bigl(q^{5/9}\bar q^{1/18}+\mathrm{c.c.}\bigr)$ \\
            & $2(q\bar q)^{1/8}$ & $2\bigl(q^{5/8}\bar q^{1/8}+\mathrm{c.c.}\bigr)$ \\
            & $(q\bar q)^{2/9}$ & $\bigl(q^{13/18}\bar q^{2/9}+\mathrm{c.c.}\bigr)$ \\
            & $(q\bar q)^{9/32}$ & $\bigl(q^{25/32}\bar q^{9/32}+\mathrm{c.c.}\bigr)$ \\
            & $(q\bar q)^{1/2}$ & $\bigl(q\,\bar q^{1/2}+\mathrm{c.c.}\bigr)$ \\
        \midrule
        $I$ & $1$ & --- \\
            & $(q\bar q)^{1/50}$ & $\bigl(q^{13/25}\bar q^{1/50}+\mathrm{c.c.}\bigr)$ \\
            & $(q\bar q)^{1/18}$ & $\bigl(q^{5/9}\bar q^{1/18}+\mathrm{c.c.}\bigr)$ \\
            & $(q\bar q)^{2/25}$ & $\bigl(q^{29/50}\bar q^{2/25}+\mathrm{c.c.}\bigr)$ \\
            & $(q\bar q)^{1/8}$ & $\bigl(q^{5/8}\bar q^{1/8}+\mathrm{c.c.}\bigr)$ \\
            & $(q\bar q)^{9/50}$ & $\bigl(q^{17/25}\bar q^{9/50}+\mathrm{c.c.}\bigr)$ \\
            & $(q\bar q)^{2/9}$ & $\bigl(q^{13/18}\bar q^{2/9}+\mathrm{c.c.}\bigr)$ \\
            & $(q\bar q)^{8/25}$ & $\bigl(q^{41/50}\bar q^{8/25}+\mathrm{c.c.}\bigr)$ \\
            & $(q\bar q)^{1/2}$ & $\bigl(q\,\bar q^{1/2}+\mathrm{c.c.}\bigr)$ \\
        \midrule
        $\widetilde O$ & $1$ & --- \\
            & $(q\bar q)^{1/18}$ & $\bigl(q^{5/9}\bar q^{1/18}+\mathrm{c.c.}\bigr)$ \\
            & $2(q\bar q)^{1/8}$ & $2\bigl(q^{5/8}\bar q^{1/8}+\mathrm{c.c.}\bigr)$ \\
            & $(q\bar q)^{2/9}$ & $\bigl(q^{13/18}\bar q^{2/9}+\mathrm{c.c.}\bigr)$ \\
            & --- & $\bigl(q^{25/32}\bar q^{9/32}+\mathrm{c.c.}\bigr)$ \\
            & $(q\bar q)^{1/2}$ & $\bigl(q\,\bar q^{1/2}+\mathrm{c.c.}\bigr)$ \\
        \bottomrule
    \end{tabular}
    \end{minipage}
    \caption{
    Left: Small-$q$ expansions of the NS characters
    $\chi_{\mathrm{NS}}^{\mathcal A_V,\pm}$ in
    Table~\ref{tab:spectator-cfts}, keeping only the terms relevant for up to massless states.
    Right: NS states of $\mathcal W_K$ relevant up to massless states, extracted from
    Eqs.~\eqref{eq:scft-tetrahedral-qexp}--\eqref{eq:scft-twisted-octahedral-qexp}.
    }
    \label{tab:w-ns-states}
\end{table}

For $(-,+)$ tachyon states, the degeneracy of each state is given by the product of $q^{1/2}$ term in the third column of left panel and the second column of the right panel in Table~\ref{tab:w-ns-states}.
For example, for $K=T$, the number of tachyons is
\begin{align}
    &\#(F)\left(\frac{1}{2},0\right)
    +2\#(F)\left(\frac{5}{9},\frac{1}{18}\right)
    +\#(F)\left(\frac{5}{8},\frac{1}{8}\right)
    +2\#(F)\left(\frac{13}{18},\frac{2}{9}\right).
    \label{eq:tachyons-T-even}
\end{align}
Here, the first term means that there are $\#(F)$ tachyons at $(h,\bar h)=(1/2,0)$ where $\#(F)$ is the number of Majorana--Weyl fermions in $V$.
The other terms are similarly interpreted.
Note that there is no tachyon in this class for $E_{8,2}^{\rm ext}$.

For $(+,-)$ tachyon states, the degeneracy is given by the third column of the right panel in Table~\ref{tab:w-ns-states}.
Again, for $K=T$ and any $V$, the number of tachyons in this class is
\begin{align}
    2\left(\frac{5}{9},\frac{1}{18}\right)
    +\left(\frac{5}{8},\frac{1}{8}\right)
    +2\left(\frac{13}{18},\frac{2}{9}\right).
    \label{eq:tachyons-T-odd}
\end{align}
In the same way, we can compute the number of tachyons for $K=O,I,\widetilde O$.
The total number of tachyons is the sum of the two classes, which is summarized in the last column of Table~\ref{tab:isolated-spectra}.
We observe that all the isolated theories have tachyons.

\begin{table}[htbp]
    \centering
    \small
    \renewcommand{\arraystretch}{1.4}
    \setlength{\tabcolsep}{1.5pt}
    \begin{tabular}{@{}l l l l c@{}}
        \toprule
        $V$ & Gauge algebra & Massless scalars & Massless fermions
            & \shortstack{Tachyons\\$K=T/O/I/\widetilde O$} \\
        \midrule
        $F^{31}$ & $\mathfrak{so}(31)$ & $\mathbf{31}\oplus\mathbf 1$ & ---
            & $191/223/255/160$ \\
        $E_{8,1}\otimes F^{15}$ & $\mathfrak{e}_8\oplus\mathfrak{so}(15)$
            & $(\mathbf 1,\mathbf{15})\oplus(\mathbf 1,\mathbf 1)$
            & $d_K\times(\mathbf 1,\mathbf{128})$ & $95/111/127/80$ \\
        $D_{12,1}^{\rm ext}\otimes F^7$ & $\mathfrak{so}(24)\oplus\mathfrak{so}(7)$
            & $(\mathbf 1,\mathbf 7)\oplus(\mathbf 1,\mathbf 1)$
            & $d_K\times(\mathbf{24},\mathbf 8)$ & $47/55/63/40$ \\
        $(E_{7,1}^{\otimes2})^{\rm ext}\otimes F^3$ & $\mathfrak{e}_7\oplus\mathfrak{e}_7\oplus\mathfrak{su}(2)$
            & $(\mathbf 1,\mathbf 1,\mathbf 3)\oplus(\mathbf 1,\mathbf 1,\mathbf 1)$
            & $d_K\times\bigl[(\mathbf{56},\mathbf 1,\mathbf 2)\oplus(\mathbf 1,\mathbf{56},\mathbf 2)\bigr]$
            & $23/27/31/20$ \\
        $A_{15,1}^{\rm ext}\otimes F$ & $\mathfrak{su}(16)$ & $2\times\mathbf 1$
            & $d_K\times(\mathbf{120}\oplus\overline{\mathbf{120}})$ & $11/13/15/10$ \\
        $E_{8,2}^{\rm ext}$ & $\mathfrak{e}_8$ & $\mathbf 1$ & $d_K\times\mathbf{248}$ & $5/6/7/5$ \\
        \bottomrule
    \end{tabular}
    \caption{
    Low-lying spectra of the isolated theories, obtained from the $q$-expansion of Eq.~\eqref{eq:T2_partition_function} other than graviton, dilaton, and antisymmetric tensor.
    For the massless fermions, $d_K=1,2,1,1$ for $K=T,O,I,\widetilde O$.
    }
    \label{tab:isolated-spectra}
\end{table}

We next discuss the massless spectrum.
The massless states from $(-,+)$ are from
\begin{align}
    q^{31/48}\bar q^{7/48}\chi_{\mathrm{NS}}^{\mathcal A_V,-}&\sim 7\,\bar q^{1/2}+\#(F)q^{1/2} + 7\dim\mathfrak{g}\,q \bar q^{1/2},
    \nonumber\\
    (q\bar q)^{1/16}Z_{\mathrm{NS}}^{\mathcal W_K,+}&\sim 1+(q\bar q)^{1/2},
\end{align}
where $\dim\mathfrak{g}$ is the dimension of the gauge algebra $\mathfrak{g}$.
We thus obtain $7\dim\mathfrak{g}+\#(F)$ massless bosons, where the first and second terms are the gauge bosons (the factor $7$ is the transverse degrees of freedom in 9d) and the scalars, respectively.
The massless scalars transform in the vector representation of $\mathfrak{so}(\#(F))$, generated by the fermion current.
The massless state from $(+,-)$ is a singlet massless scalar for all patterns of $V$ and $K$.
The massless fermions arise from the R sector, whose characters have the small-$q$ expansions listed in Table~\ref{tab:character-expansions-r}.
The charge under the gauge algebra is read off from the smallest conformal dimension contribution to the R-sector character in Table~\ref{tab:spectator-cfts}.
The full massless spectrum (other than the graviton, dilaton, and antisymmetric tensor) is summarized in Table~\ref{tab:isolated-spectra}.

\begin{table}[htbp]
    \centering
    \small
    \renewcommand{\arraystretch}{1.15}
    \setlength{\tabcolsep}{5pt}
    \begin{tabular}{@{}l l @{\hspace{8mm}} l l@{}}
        \toprule
        $V$ & $q^{31/48}\chi_{\mathrm R}^V$ & $V$ & $q^{31/48}\chi_{\mathrm R}^V$ \\
        \midrule
        $F^{31}$ & $\cdots$
        & $(E_{7,1}^{\otimes2})^{\rm ext}\otimes F^3$ & $224\,q^{15/16}+\cdots$ \\
        $E_{8,1}\otimes F^{15}$ & $128\,q^{15/16}+\cdots$
        & $A_{15,1}^{\rm ext}\otimes F$ & $240\,q^{15/16}+\cdots$ \\
        $D_{12,1}^{\rm ext}\otimes F^7$ & $192\,q^{15/16}+\cdots$
        & $E_{8,2}^{\rm ext}$ & $248\,q^{15/16}+\cdots$ \\
        \bottomrule
    \end{tabular}

    \vspace{3mm}

    \begin{tabular}[t]{@{}l@{}}
        \toprule
        $\bar q^{7/48}\,\overline{S_7}$ \\
        \midrule
        $8\,\bar q^{7/16}+\cdots$ \\
        \bottomrule
    \end{tabular}
    \hspace{12mm}
    \begin{tabular}[t]{@{}c l@{}}
        \toprule
        $\mathcal W_K$ & $(q\bar q)^{1/16}Z^{\mathcal W_K}_{10}$ \\
        \midrule
        $T$ & $(q\bar q)^{1/16}+\cdots$ \\
        $O$ & $2\,(q\bar q)^{1/16}+\cdots$ \\
        $I$ & $(q\bar q)^{1/16}+\cdots$ \\
        $\widetilde O$ & $(q\bar q)^{1/16}+\cdots$ \\
        \bottomrule
    \end{tabular}
    \caption{
    Upper: small-$q$ expansions of the Ramond characters $\chi_{\mathrm R}^V$ in
    Table~\ref{tab:spectator-cfts}.
    Lower left: small-$q$ expansion of $\overline{S_7}$ of
    $\overline{F^7}$.
    Lower right: small-$q$ expansions of $Z^{\mathcal W_K}_{10}$, which enters Eq.~\eqref{eq:gso-r-sector}.
    For all panels, only the terms that contribute to massless states are kept.
    }
    \label{tab:character-expansions-r}
\end{table}

Finally, we argue that these theories are isolated in the context of the heterotic string.
Candidates for continuous deformations are the massless scalars in Table~\ref{tab:isolated-spectra}.
By denoting these marginal operators as $\mathcal{O}_s$, we consider the OPE of them:
\begin{align}
    \mathcal{O}_s(z)\mathcal{O}_t(0)\sim \frac{C_{stu}}{|z|^2}\mathcal{O}_u(0)+\cdots.
\end{align}
The deformation $\lambda_s\mathcal{O}_s$ ($\lambda_s$ is the deformation parameter) is not exactly marginal if $C_{stu}\lambda_s\lambda_t\neq0$ for some $u$~\cite{Cardy:1996xt,Dijkgraaf:1987jt}.
It is convenient to study the theory before orbifolding, that is, left-moving $V$ plus $c=3/2$ SCFT at the free-fermion point.
In this case, we have the left-moving $h=1$ currents 
\begin{align}
    &J^{AB}(z)=i\psi^A\psi^B(z),
    &&J^{i}(z)=\frac{i}{2}\epsilon^{ijk}\psi^j\psi^k(z),
    &&J^{Ai}(z)=i\psi^A\psi^i(z),
\end{align}
where $\psi^A$ and $\psi^i$ are the Majorana--Weyl fermions in $V$ and the free-fermion $c=3/2$ SCFT, respectively.
These generate the $\mathfrak{so}(\#(F)+3)$ current algebra.
Similarly, we have the right-moving $\bar h=1$ $\mathfrak{so}(3)$ current $\bar J^i(\bar z)$.
We consider the following combinations invariant under the diagonal $SO(3)$,\footnote{We consider the marginal operator in $0$-picture.}
\begin{align}
    &\mathcal{I}=\sum_i J^i {\bar J^i},
    &&\Omega_A = \sum_i J^{Ai} {\bar J^i}.
    \label{eq:marginal-operators}
\end{align}
Here $\mathcal{I}$ and $\Omega_A $ are singlet and vector representations under $\mathfrak{so}(\#(F))$.
These two correspond to the massless scalars in Table~\ref{tab:isolated-spectra}.
Therefore, what we need to check is the OPE of these operators.
Note that the OPEs among the currents are
\begin{align}
    &J^i(z)J^j(0)\sim\frac{\delta^{ij}}{z^2}-i\epsilon^{ijk}\frac{J^k}{z},
    \quad J^i(z)\,J^{Aj}(0)\sim-i\epsilon^{ijk}\dfrac{J^{Ak}(0)}{z},\nonumber\\
    &J^{Ai}(z)J^{Bj}(0)\sim\dfrac{\delta^{AB}\delta^{ij}}{z^2}-\dfrac{i}{z}\left[\delta^{AB}\epsilon^{ijk}J^k+\delta^{ij}J^{AB}\right].
\end{align}
Then, we observe
\begin{align}
    &\mathcal{I}(z)\mathcal{I}(0)
    \sim \frac{3}{|z|^4} - \frac{2}{|z|^2}\mathcal{I}+\cdots,
    &&\mathcal{I}(z)\Omega_A(0)
    \sim - \frac{2}{|z|^2}\Omega_A+\cdots, 
\end{align}
\begin{align}
    &\Omega_A(z)\Omega_B(0)
    \sim \frac{3\delta^{AB}}{|z|^4}-\frac{3i J^{AB}}{z\bar z^2}- \frac{2\delta^{AB}\mathcal{I}}{|z|^2}+\cdots.
\end{align}
Using the above OPEs, for $\lambda_s\mathcal{O}_s=\lambda_{\mathcal{I}}\mathcal{I}+\sum_A\lambda_A\Omega_A$, we observe
\begin{align}
    \lambda_s\mathcal{O}_s(z)\lambda_t\mathcal{O}_t(0)
    \sim -\frac{2\bigl(\lambda_{\mathcal{I}}^2+\sum_A\lambda_A^2\bigr)\mathcal{I}+4\lambda_{\mathcal{I}}\sum_A\lambda_A\Omega_A}{|z|^2}+\cdots.
    \label{eq:deformation-ope}
\end{align}
This indicates that the solution of $C_{stu}\lambda_s\lambda_t=0$ for any $u$ is $\lambda_{\mathcal{I}}=\lambda_A=0$, which means that there is no exactly marginal deformation.

\subsection{Absence of factorization points in 2d}
\label{sec:isolation-2d}

The classification of the non-supersymmetric heterotic strings~\cite{DeFreitas:2024ztt} uses the torus compactification to 2d, and moves the theory to the factorization point of $c_L=24$ and $c_R=12$ CFTs.
Namely, its targets are the theories that have a factorization point.
Since our new branches do not seem to fit into this classification, we expect that they do not have a factorization point.
Here, focusing on the isolated theories $K=T,O,I$, we show that this is indeed the case.
The case of $K=\widetilde O$ is left for future investigation.

As we have discussed in the previous subsection, the isolated theories are isolated as 9d heterotic strings, meaning that there is no exactly marginal deformation.
After compactifying on $T^7$, the worldsheet theory is of the form $\mathcal{W}_K\otimes$(other parts).
At this stage, we have exactly marginal deformations, i.e., the moduli of $T^7$ and Wilson lines belonging to the other parts.
However, these deformations alone do not lead to the factorization point as the $\mathcal{W}_K$ part does not change.
The question is whether there are other exactly marginal deformations that can change the $\mathcal{W}_K$ part.
Here, we show that there are no such exactly marginal operators.
The following argument holds for any $V$ and for $K=T,O,I$.

There are two classes of new candidates for such deformations. The first class consists of the 9d tachyonic states combined with $e^{ip\cdot X}$ operators, where $p\in\Gamma^{7,7}$ is the internal momentum, and $X$ is the compact boson of $T^7$.
These may become marginal on special loci of the Narain moduli space.
We call such marginal operators $\mathcal T_\alpha$.
To be concrete, the 9d tachyonic states are summarized in Table~\ref{tab:isolated-spectra} (see also Eqs.~\eqref{eq:tachyons-T-even} and \eqref{eq:tachyons-T-odd} for $K=T$).
The second class is the state corresponding to $(q\bar q)^{1/2}$ in Table~\ref{tab:w-ns-states} (column $(q \bar q)^{1/16}Z^{\mathcal W_K,+}_{\mathrm{NS}}$), combined with a $(h,\bar h)=(1/2,0)$ state appearing after $T^7$ compactification.
We call such marginal operators $\tilde{\Omega}_a$.
The structures of $\mathcal T_\alpha$ and $\tilde{\Omega}_a$ are
\begin{align}
    &\mathcal T_\alpha: (\text{9d tachyon state})\times e^{ip\cdot X},
    &&\tilde{\Omega}_a: \sum_i i\xi_a\psi^i{\bar J}^i,
    \label{eq:T-alpha-structure}
\end{align}
where $(p_L,p_R)$ is chosen such that the total weight becomes marginal, $\xi_a$ is the free fermion corresponding to the $(h,\bar h)=(1/2,0)$ state, and $\psi^i, {\bar J^i}$ are the same as in the previous subsection.
Here $\mathcal T_\alpha$ denotes the $0$-picture operator corresponding to the state on the right-hand side, and $\tilde{\Omega}_a$ is also written in the $0$-picture, as in Eq.~\eqref{eq:marginal-operators}.
Note that we do not consider the tachyon corresponding to NS vacuum (first term in Eq.~\eqref{eq:tachyons-T-even}) since the deformation corresponding to it is just the identity operator on $\mathcal{W}_K$.
All the relevant tachyon states in $\mathcal{T}_\alpha$ come from the twisted sector of the original free-fermion CFT as the conformal weight does not belong to $\tfrac12\mathbb{Z}$.
The expression for $\mathcal{T}_\alpha$ in Eq.~\eqref{eq:T-alpha-structure} is at vanishing Wilson lines.
More generally, in the presence of Wilson lines, $\mathcal T_\alpha$ is the product of a twisted-sector state of $\mathcal W_K$ in Table~\ref{tab:w-ns-states} and an operator of the other parts, and the argument below uses only this property.

As in the previous subsection, we consider the deformation $\lambda_s\mathcal{O}_s=\lambda_{\mathcal{I}}\mathcal{I}+\sum_A\lambda_A \Omega_A+\sum_a\tilde\lambda_a\tilde{\Omega}_a+\sum_\alpha\bigl(\lambda_\alpha\mathcal{T}_\alpha+\lambda_{\alpha}^*\mathcal{T}^\dagger_\alpha\bigr)$.
We are done if $C_{stu}\lambda_s\lambda_t\neq0$ for some $u$.
In the following, we show this is the case for $u=\mathcal{I}$.
Explicitly, we have
\begin{align}
    C_{st\mathcal{I}}\lambda_s\lambda_t
    &=\lambda_{\mathcal{I}}^2C_{\mathcal{I}\mathcal{I}\mathcal{I}}
    +\sum_A\lambda_A^2C_{\Omega_A\Omega_A\mathcal{I}}
    +\sum_a\tilde\lambda_a^2C_{\tilde{\Omega}_a\tilde{\Omega}_a\mathcal{I}}
    +2\sum_\alpha|\lambda_\alpha|^2C_{\mathcal T_\alpha^\dagger\mathcal T_\alpha\mathcal I}
    \nonumber\\
    &=-2\lambda_{\mathcal{I}}^2
    -2\sum_A\lambda_A^2
    +\sum_a\tilde\lambda_a^2C_{\tilde{\Omega}_a\tilde{\Omega}_a\mathcal{I}}
    +2\sum_\alpha|\lambda_\alpha|^2C_{\mathcal T_\alpha^\dagger\mathcal T_\alpha\mathcal I}.
    \label{eq:quadratic-form-I}
\end{align}
Here we have used Eq.~\eqref{eq:deformation-ope}.

The computation of $C_{\tilde{\Omega}_a\tilde{\Omega}_a\mathcal{I}}$ is similar to that of $C_{\Omega_A\Omega_A\mathcal{I}}$.
Indeed, because $\xi_a$ obeys the OPE of a free fermion, we see
\begin{align}
    \tilde\Omega_a(z)\tilde\Omega_b(0)\sim\frac{3\delta_{ab}}{|z|^4}+\frac{3\xi_a\xi_b}{z\bar z^2}-\frac{2\delta_{ab}\,\mathcal I}{|z|^2}+\cdots,
\end{align}
from which we obtain $C_{\tilde{\Omega}_a\tilde{\Omega}_a\mathcal{I}}=-2$.

Now we compute $C_{\mathcal T_\alpha^\dagger\mathcal T_\alpha\mathcal I}$, which is defined by
\begin{align}
    \mathcal T_\alpha^\dagger(z)\,\mathcal T_\beta(0)\sim\cdots+C_{\mathcal T_\alpha^\dagger\mathcal T_\beta\mathcal I}\frac{\mathcal I(0)}{|z|^2}+\cdots.
\end{align}
This OPE coefficient is related to the three-point function:
\begin{align}
    &C_{\mathcal T^\dagger\mathcal T\mathcal I}\,\langle\mathcal I|\mathcal I\rangle
    =\langle\mathcal T^\dagger\,\mathcal I\,\mathcal T\rangle
    =C_{{\mathcal I}{\mathcal T}{\mathcal T}}\,\langle\mathcal T|\mathcal T\rangle
    &&\Rightarrow
    &&C_{\mathcal T^\dagger\mathcal T\mathcal I}=\frac{\langle\mathcal T|\mathcal T\rangle}{\langle\mathcal I|\mathcal I\rangle}C_{{\mathcal I}{\mathcal T}{\mathcal T}}.
    \label{eq:three-point-relation}
\end{align}
Here the OPE coefficient $C_{{\mathcal I}{\mathcal T}{\mathcal T}}$ is given by the relation
\begin{align}
    \mathcal I(z)\,\mathcal T_\alpha(0)\sim\frac{C_{\mathcal I\mathcal T_\alpha\mathcal T_\beta}}{|z|^2}\,\mathcal T_\beta(0)+\cdots.
    \label{eq:I-T-ope}
\end{align}

\begin{figure}[H]
    \centering
    \begin{tikzpicture}[
        defect/.style={line width=0.9pt, draw=blue!60!black,
            postaction={decorate},
            decoration={markings, mark=at position 0.6 with {\arrowreversed{Stealth[length=2.2mm]}}}},
        pt/.style={circle, fill=black, inner sep=1.4pt}]
        \draw[defect] (0,0) -- (4.6,0);
        \node[pt] at (0,0) {};
        \node[left] at (-0.1,0) {$\mathcal T$};
        \node[above] at (4.9,0.05) {$L_g$};
        \node[pt, fill=red!70!black] at (1.2,0.9) {};
        \node[above] at (1.2,1.0) {$\mathcal I$};
        \draw[dashed, -{Stealth[length=2mm]}] (1.2,0.75) -- (1.2,-0.75);
        \node[below] at (1.2,-0.8) {$\mathcal I$};
        \node[pt, fill=red!70!black] at (3.6,0.9) {};
        \node[above] at (3.6,1.0) {$J^1\pm iJ^2$};
        \draw[dashed, -{Stealth[length=2mm]}] (3.6,0.75) -- (3.6,-0.75);
        \node[below] at (3.6,-0.8) {$e^{\mp2\pi  i\nu}\,(J^1\pm iJ^2)$};
    \end{tikzpicture}
    \caption{
    An operator $\mathcal T$ is at the end of the topological line $L_g$.
    The operator $\mathcal I$~\eqref{eq:marginal-operators} crosses $L_g$ freely, while $J^1\pm iJ^2$ acquires the phase $e^{\mp 2\pi i\nu}$.
    }
    \label{fig:defect-line}
\end{figure}
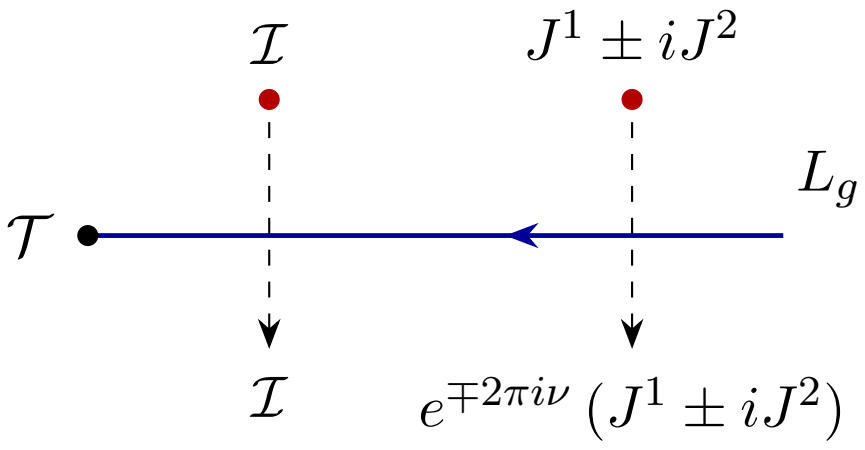

To obtain $C_{\mathcal I\mathcal T_\alpha\mathcal T_\beta}$, it is convenient to recall that $\mathcal{T}_\alpha$ is the twisted operator, that is, it is an end point of the topological line $L_g$ implementing the rotation $g$ by angle $2\pi\nu\,(0<\nu\leq1/2)$ around the $3$-axis (an element of $SO(3)$).\footnote{By using $SO(3)$ symmetry of free-fermion theory and $\mathcal{I}$, we can choose the rotation axis to be the $3$-axis without loss of generality.}
See also Figure~\ref{fig:defect-line}.
This line operator is given by the exponential of the current integrated along $L_g$:
\begin{align}
    \exp\left[\nu\int_{L_g}\left(J^3dz-\bar J^3d\bar z\right)\right]=e^{i\nu(\phi_L-\phi_R)}.
\end{align}
Note that we have used that the charge of $U(1)$ rotation around the $3$-axis is $\frac{1}{2\pi i}\int\left(J^3dz-\bar J^3d\bar z\right)$, and we have defined the bosonizations $J^3=
i \partial\phi_L$ and $\bar{J}^3=i {\bar\partial}\phi_R$.

Now we can compute $C_{\mathcal I\mathcal T_\alpha\mathcal T_\beta}$.
The term $J^3 {\bar J}^3\subset \mathcal{I}$ gives $U(1)_{J^3}$ and $U(1)_{\bar J^3}$ charges of the corresponding state.
Since the state $\mathcal{T}_\alpha$ is either the ground state or an excited state in the twisted sector, its charges are $(\nu+m,-\nu+n)$ where $m,n\in\mathbb{Z}$.
In order for the corresponding state not to be massive, $|\nu+m|\leq\sqrt{2}$ and $|-\nu+n|\leq1$ are required.
Moreover, the orbifold projection in the twisted sector requires $\nu(m+n)\in\mathbb{Z}$ (projection is done by the centralizer of $g$).
Combining the conditions above, we get $m+n=0$.
Regarding the other terms such as $J^1\pm iJ^2$, they lead to fractional powers of $z$ or $\bar z$ in the OPE, and thus do not contribute to $C_{\mathcal I\mathcal T_\alpha\mathcal T_\beta}$.
Consequently, we have
\begin{align}
    C_{\mathcal I\mathcal T_\alpha\mathcal T_\beta}=\delta_{\alpha\beta}\left(\nu+m\right)\left(-\nu+n\right)
    =-\delta_{\alpha\beta}\left(\nu+m\right)^2.
\end{align}
Using Eqs.~\eqref{eq:quadratic-form-I}, \eqref{eq:three-point-relation}, $C_{\tilde{\Omega}_a\tilde{\Omega}_a\mathcal{I}}=-2$, and $\langle\mathcal T|\mathcal T\rangle, \langle\mathcal I|\mathcal I\rangle>0$, we observe that $C_{st\mathcal{I}}\lambda_s\lambda_t\neq0$ for non-trivial $\lambda$.
We conclude that the isolated theories other than $K=\widetilde{O}$ cannot be continuously deformed to the factorization point.

\subsection{The new family: the \texorpdfstring{$E_8$}{E8} string on \texorpdfstring{$S^1/\mathbb Z_2$}{S1/Z2}}
Here, we consider the spectrum of the branch $\orbbranch$, which is realized by the non-supersymmetric $E_8$ string on an orbifold $S^1/\mathbb{Z}_2$.  
To see the spectrum, for the $E_{8,2}^{\rm ext}$ side, we use the small-$q$ expansions of the characters in Sec.~\ref{sec:tachyons-massless}.
The relevant expansions are
\begin{align}
    &q^{31/48}{\bar q}^{7/48}\chi_{\rm NS}^{\mathcal{A}_{V},+}=1+\cdots,
    &&q^{31/48}{\bar q}^{7/48}\chi_{\rm NS}^{\mathcal{A}_{V},-}=7\,{\bar q}^{1/2}+1736q{\bar q}^{1/2}+\cdots,\nonumber\\
    &q^{31/48}\chi_{\mathrm R}^{V}=248\,q^{15/16}+\cdots,
    &&\bar q^{7/48}\,\overline{S_7}=8\,\bar q^{7/16}+\cdots.
\end{align}
Regarding the $\mathcal W_{\mathrm{orb}}$ side, we have the following expansions:
\begin{align}
    (q\bar q)^{1/16}Z^{\mathcal W_{\mathrm{orb}},+}_{\mathrm{NS}}
    &=1+2(q\bar q)^{1/8}
      +(q\bar q)^{\frac{1}{8r^2}}+(q\bar q)^{\frac{r^2}{2}}
      +(q\bar q)^{1/2}
      \nonumber\\
    &\quad
      +\Bigl(q^{\frac12(\frac{1}{2r}+r)^2}\bar q^{\frac12(\frac{1}{2r}-r)^2}
      +\mathrm{c.c.}\Bigr)+\cdots,
    \label{eq:orb-ns-even-qexp}\\
    (q\bar q)^{1/16}Z^{\mathcal W_{\mathrm{orb}},-}_{\mathrm{NS}}
    &=\bigl(q^{1/2}+\bar q^{1/2}\bigr)
      \Bigl[2(q\bar q)^{1/8}
      +\sum_{m\ge1}(q\bar q)^{\frac{m^2}{8r^2}}
      +\sum_{n\ge1}(q\bar q)^{\frac{n^2r^2}{2}}
      \nonumber\\
    &\quad
      +\Bigl(q^{\frac12(\frac{1}{2r}+r)^2}\bar q^{\frac12(\frac{1}{2r}-r)^2}
      +\mathrm{c.c.}\Bigr)\Bigr]
      +\bigl(q\,\bar q^{1/2}+\mathrm{c.c.}\bigr)+\cdots,
    \label{eq:orb-ns-odd-qexp}\\
    (q\bar q)^{1/16}Z^{\mathcal W_{\mathrm{orb}}}_{10}
    &=(q\bar q)^{1/16}
      \Bigl[3+2(q\bar q)^{\frac{1}{8r^2}}+2(q\bar q)^{\frac{r^2}{2}}
      +\cdots\Bigr].
    \label{eq:orb-r-qexp}
\end{align}

From $(-,+)$, we have the gauge bosons of the $\mathfrak{e}_8$ gauge algebra.
From $(+,-)$, we have the following potential tachyon states:
\begin{align}
    2\left(\frac{5}{8},\frac{1}{8}\right)
    +\sum_{m\ge1}\left(\frac{1}{2}+\frac{m^2}{8r^2},\frac{m^2}{8r^2}\right)
    +\sum_{n\ge1}\left(\frac{1}{2}+\frac{n^2r^2}{2},\frac{n^2r^2}{2}\right).
    \label{eq:orb-tachyons}
\end{align}
The first term corresponds to the two tachyons independent of the radius.
The states in the two sums are tachyonic for $r>m/2$ and $r<1/n$, respectively.
We also have the massless scalar from $
q{\bar q}^{1/2}$ term in the second line of Eq.~\eqref{eq:orb-ns-odd-qexp} (corresponding to the radion).
The R sector gives three massless fermions in the adjoint representation of $\mathfrak{e}_8$.
To summarize, the spectrum (other than graviton, dilaton, and antisymmetric tensor) at generic radius is
\begin{align}
    &\text{Gauge algebra: }\mathfrak{e}_8,
    &&\text{Tachyons: Eq.~\eqref{eq:orb-tachyons}},\nonumber\\
    &\text{Massless fermions: }3\times\mathbf{248},
    &&\text{Massless scalars: }\mathbf{1}.
\end{align}
A qualitative difference from the other continuous branches is that we do not have $\mathfrak{e}_8$-charged massless scalars at any radius.

At the special radius $r=1/\sqrt{2}$, the state corresponding to the second line in Eq.~\eqref{eq:orb-ns-even-qexp} becomes massless, and the gauge algebra is enhanced to $\mathfrak{e}_8\oplus\mathfrak{u}(1)$.
The analogous term in Eq.~\eqref{eq:orb-ns-odd-qexp} also leads to a massless scalar.
Combining with the radion, this scalar is charged under the $\mathfrak{u}(1)$.
This is understood from the fact that, for the circle branch, $\mathfrak{su}(2)$ level 1 current algebra is realized at $r=1/\sqrt{2}$, and the radion becomes a member of the $\mathfrak{su}(2)$ triplet.
The orbifold projection breaks $\mathfrak{su}(2)$ to $\mathfrak{u}(1)$ and removes one component of the triplet, leaving the other two components as a charged scalar.
There are no new exactly marginal directions at this radius since the directions corresponding to the two massless scalars are identified by the gauge symmetry.\footnote{This is in contrast to Ref.~\cite{Dixon:1988ac}, where the new exactly marginal deformation emerges at this radius.
The difference is that Ref.~\cite{Dixon:1988ac} allows the redefinition of the right-moving supercurrent at the intersection point, while the heterotic string does not allow it.
}
There are also other special radii $r=m/2,\,1/n$ where the potentially tachyonic states become massless.
The corresponding deformations are nothing but the $\mathcal N=(1,1)$ marginal deformations considered in Ref.~\cite{Dixon:1988ac}.
For $r\neq1,1/2$, they do not lead to other branches~\cite{Dixon:1988ac,Wendland:2004pp} as they are not exactly marginal.
For $r=1$ (T-dual to $r=1/2$), there are new exactly marginal deformations, but they are equivalent to the radius deformation by the discrete gauge symmetry.\footnote{This corresponds to permuting the three axes of the three-free-fermion description before $\mathbb{Z}_2\times\mathbb{Z}_2$ gauging (see Figure~\ref{fig:scft-orbifold-web}).}
Therefore, we conclude that the branch $\orbbranch$ is disconnected from the other branches.

\section{Summary and discussion}
\label{sec:summary}
We have found $25$ new connected components of the moduli space of non-supersymmetric heterotic strings in 9d.
One of them is the non-supersymmetric $E_8$ string on an orbifold $S^1/\mathbb{Z}_2$, parametrized by the radius.
The other $24$ branches are isolated, i.e., they do not have any exactly marginal deformations other than the dilaton.
We do not claim that we have exhausted all the possibilities.
For example, the classification of $c=3/2$ SCFTs may be incomplete.\footnote{Recently, the classification of unitary $c=1$ CFTs with discrete spectrum by Ginsparg~\cite{Ginsparg:1987eb} has been shown to be complete~\cite{Eberhardt:2026qqm}.
It is interesting to see if their method can be generalized to $c=3/2$ SCFTs.}
Moreover, while Ref.~\cite{Dixon:1988ac} considers the $\mathcal{N}=(1,1)$ supersymmetry, the heterotic string only requires $\mathcal{N}=(0,1)$.
These suggest that there may be other branches in the 9d heterotic string.

Another direction is to relax the assumption of the factorization of $V\otimes\mathcal{W}$.
In fact, one of the known branches, dubbed $\mathcal{B}_{\mathrm{IIb}}$, is not realized in this way, but is realized as a $\mathbb{Z}_2$ orbifold.
Various orbifolds of $V\otimes\mathcal{W}$ may lead to new branches, and this direction is pursued in Ref.~\cite{Ishige}.

\acknowledgments
We thank Arata Ishige for useful discussions.
This work was supported in part by JSPS KAKENHI Grant No. JP24K07035 and by JST BOOST Program Japan Grant No. JPMJBY25E1.
The construction used in this work emerged from conversations with AI (OpenAI's Codex and Anthropic's Claude Code).
These were also used to assist in writing the manuscript and checking equations.
The author takes full responsibility for the content of the paper.

\appendix

\section{Small-\texorpdfstring{$q$}{q} expansions}
\label{app:q-expansions}

This appendix records the small-$q$ expansions of the partition functions
Eqs.~\eqref{eq:scft-tetrahedral-closed}--\eqref{eq:scft-octahedral-twisted-closed}
of the isolated $c=\tfrac32$ SCFTs $\mathcal W_K$, $K=T,O,I,\widetilde O$.
A state of weights $(h,\bar h)$ contributes $q^{h-1/16}\bar q^{\bar h-1/16}$, and we show the low-lying terms, including all those relevant for the massless states:
\begin{align}
    Z^{\mathcal W_T}_{0b}
    &=(q\bar q)^{-1/16}\Bigl[
      1+2(q\bar q)^{1/18}+(q\bar q)^{1/8}+2(q\bar q)^{2/9}+(q\bar q)^{1/2}
    \nonumber\\
    &\qquad
      +(-1)^b\Bigl(
        2\bigl(q^{1/18}\bar q^{5/9}+\mathrm{c.c.}\bigr)
        +\bigl(q^{1/8}\bar q^{5/8}+\mathrm{c.c.}\bigr)
    \nonumber\\
    &\qquad\qquad
        +2\bigl(q^{2/9}\bar q^{13/18}+\mathrm{c.c.}\bigr)
        +\bigl(q^{1/2}\bar q+\mathrm{c.c.}\bigr)
      \Bigr)+\cdots\Bigr],
    \nonumber\\
    Z^{\mathcal W_T}_{10}
    &=1+4(q\bar q)^{1/72}+2(q\bar q)^{1/8}+4(q\bar q)^{25/72}+\cdots,
    \label{eq:scft-tetrahedral-qexp}\displaybreak[1]\\
    Z^{\mathcal W_O}_{0b}
    &=(q\bar q)^{-1/16}\Bigl[
      1+(q\bar q)^{1/32}+(q\bar q)^{1/18}+2(q\bar q)^{1/8}+(q\bar q)^{2/9}
      +(q\bar q)^{9/32}+(q\bar q)^{1/2}
    \nonumber\\
    &\qquad
      +(-1)^b\Bigl(
        \bigl(q^{1/32}\bar q^{17/32}+\mathrm{c.c.}\bigr)
        +\bigl(q^{1/18}\bar q^{5/9}+\mathrm{c.c.}\bigr)
    \nonumber\\
    &\qquad\qquad
        +2\bigl(q^{1/8}\bar q^{5/8}+\mathrm{c.c.}\bigr)
        +\bigl(q^{2/9}\bar q^{13/18}+\mathrm{c.c.}\bigr)
    \nonumber\\
    &\qquad\qquad
        +\bigl(q^{9/32}\bar q^{25/32}+\mathrm{c.c.}\bigr)
        +\bigl(q^{1/2}\bar q+\mathrm{c.c.}\bigr)
      \Bigr)+\cdots\Bigr],
    \nonumber\\
    Z^{\mathcal W_O}_{10}
    &=2+2(q\bar q)^{1/72}+2(q\bar q)^{1/32}+2(q\bar q)^{1/8}
      +2(q\bar q)^{9/32}+2(q\bar q)^{25/72}+\cdots,
    \label{eq:scft-octahedral-qexp}\displaybreak[1]\\
    Z^{\mathcal W_I}_{0b}
    &=(q\bar q)^{-1/16}\Bigl[
      1+(q\bar q)^{1/50}+(q\bar q)^{1/18}+(q\bar q)^{2/25}+(q\bar q)^{1/8}
    \nonumber\\
    &\qquad
      +(q\bar q)^{9/50}+(q\bar q)^{2/9}+(q\bar q)^{8/25}+(q\bar q)^{1/2}
    \nonumber\\
    &\qquad
      +(-1)^b\Bigl(
        \bigl(q^{1/50}\bar q^{13/25}+\mathrm{c.c.}\bigr)
        +\bigl(q^{1/18}\bar q^{5/9}+\mathrm{c.c.}\bigr)
        +\bigl(q^{2/25}\bar q^{29/50}+\mathrm{c.c.}\bigr)
    \nonumber\\
    &\qquad\qquad
        +\bigl(q^{1/8}\bar q^{5/8}+\mathrm{c.c.}\bigr)
        +\bigl(q^{9/50}\bar q^{17/25}+\mathrm{c.c.}\bigr)
        +\bigl(q^{2/9}\bar q^{13/18}+\mathrm{c.c.}\bigr)
    \nonumber\\
    &\qquad\qquad
        +\bigl(q^{8/25}\bar q^{41/50}+\mathrm{c.c.}\bigr)
        +\bigl(q^{1/2}\bar q+\mathrm{c.c.}\bigr)
      \Bigr)+\cdots\Bigr],
    \nonumber\\
    Z^{\mathcal W_I}_{10}
    &=1+2(q\bar q)^{1/200}+2(q\bar q)^{1/72}+2(q\bar q)^{9/200}+2(q\bar q)^{1/8}
    \nonumber\\
    &\qquad
      +2(q\bar q)^{49/200}+2(q\bar q)^{25/72}+2(q\bar q)^{81/200}+\cdots,
    \label{eq:scft-icosahedral-qexp}\displaybreak[1]\\
    Z^{\mathcal W_{\widetilde O}}_{0b}
    &=(q\bar q)^{-1/16}\Bigl[
      1+(q\bar q)^{1/18}+2(q\bar q)^{1/8}+(q\bar q)^{2/9}+(q\bar q)^{1/2}
    \nonumber\\
    &\qquad
      +(-1)^b\Bigl(
        \bigl(q^{1/18}\bar q^{5/9}+\mathrm{c.c.}\bigr)
        +2\bigl(q^{1/8}\bar q^{5/8}+\mathrm{c.c.}\bigr)
        +\bigl(q^{2/9}\bar q^{13/18}+\mathrm{c.c.}\bigr)
    \nonumber\\
    &\qquad\qquad
        +\bigl(q^{9/32}\bar q^{25/32}+\mathrm{c.c.}\bigr)
        +\bigl(q^{1/2}\bar q+\mathrm{c.c.}\bigr)
      \Bigr)+\cdots\Bigr],
    \nonumber\\
    Z^{\mathcal W_{\widetilde O}}_{10}
    &=1+2(q\bar q)^{1/72}+2(q\bar q)^{1/32}+2(q\bar q)^{9/32}+2(q\bar q)^{25/72}+\cdots.
    \label{eq:scft-twisted-octahedral-qexp}
\end{align}

\section{Rank-\texorpdfstring{$0$}{0} points in the \texorpdfstring{$\mathcal{A}_{\mathrm I}$}{A\_I} component}
\label{app:rank-zero-branch}

\begin{figure}[htbp]
\centering
\begin{tikzpicture}[>=stealth,
  branch/.style={draw,thick,circle,minimum size=3.2cm,inner sep=0pt,align=center},
  pt/.style={circle,fill,inner sep=1.6pt}]
  \draw[thick,dashed,rounded corners=10pt] (-2.2,-2.9) rectangle (8.6,2.9);
  \node[fill=white,inner sep=4pt] at (-1.2,2.9) {$\mathcal A_{\rm I}$};
  \node[branch] (circ) at (0,0) {circle branch\\[2pt] $S^1$\\[2pt] rank $18$};
  \node[branch] (Mrefl) at (3.2,0) {$\mathcal M_{\rm refl}$\\[2pt] $S^1/\mathbb Z_2$};
  \node[branch] (Mzero) at (6.4,0) {$\mathcal M_0$\\[2pt] rank $0$};
  \node[pt] (Tcirc) at (1.6,0) {};
  \node[pt] (THiggs) at (4.8,0) {};
  \node[align=center] (Tcirclab) at (1.6,2.0) {$\mathcal{T}_{D_{12}}/\langle g\rangle$};
  \node[align=center] (THiggslab) at (4.8,-2.0) {$\mathcal{T}_{\mathrm{Higgs}}$};
  \draw[->] (Tcirclab) -- (1.6,0.15);
  \draw[->] (THiggslab) -- (4.8,-0.15);
\end{tikzpicture}
\caption{Schematic picture of the branches in the $\mathcal A_{\rm I}$ component (dashed frame).
The circle branch and the reflection branch $\mathcal M_{\rm refl}$ meet at $\mathcal{T}_{D_{12}}/\langle g\rangle$.
Similarly, $\mathcal M_{\rm refl}$ and the rank $0$ branch $\mathcal M_0$ meet at $\mathcal{T}_{\mathrm{Higgs}}$.
The ranks mean the rank of the gauge group including graviphoton at the generic point.}
\label{fig:ai-rank-zero-branches}
\end{figure}
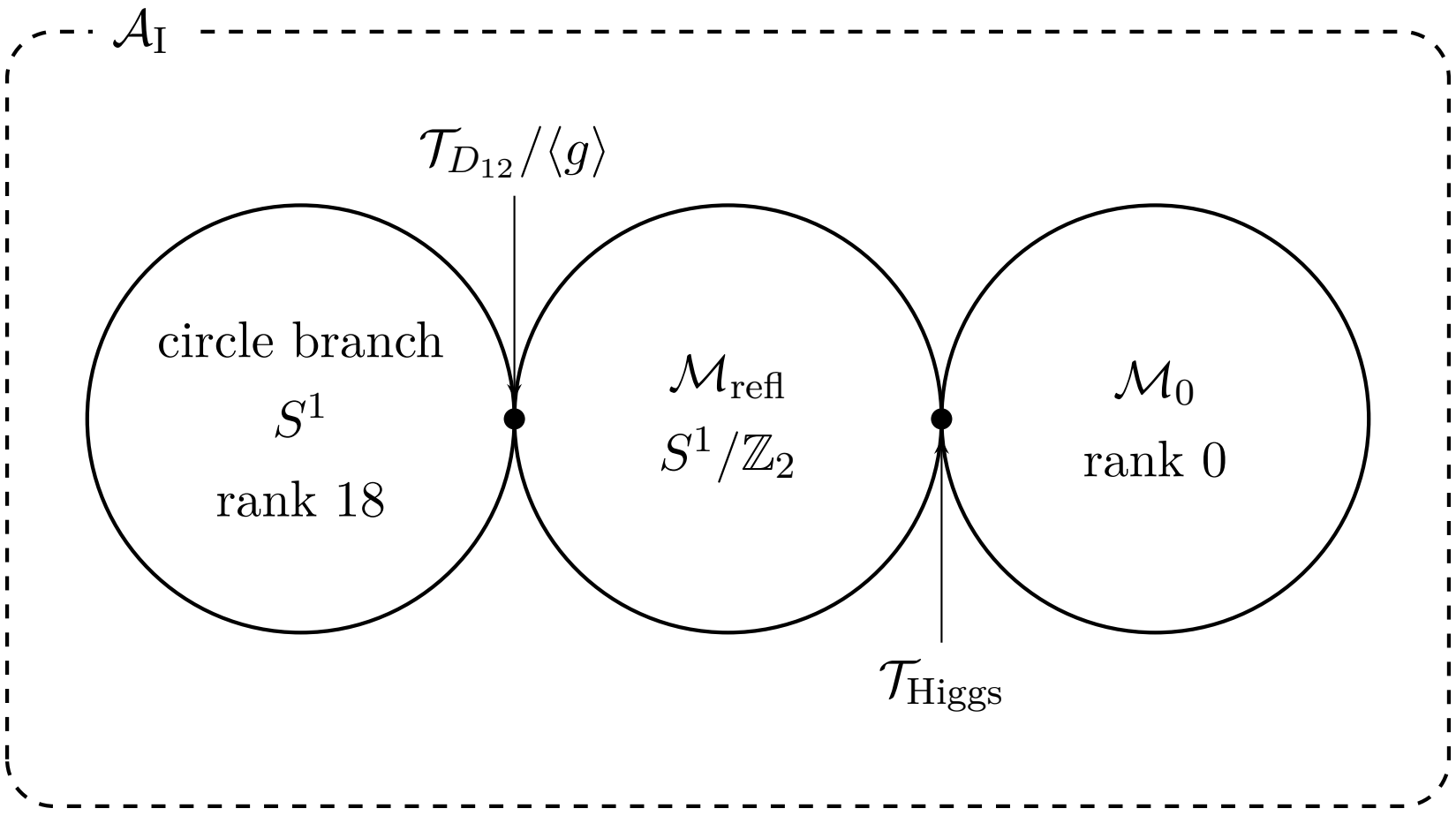

In this appendix, we explain how to reach the rank $0$ points in the $\mathcal A_{\rm I}$ component.
The schematic picture is shown in Figure~\ref{fig:ai-rank-zero-branches}.
We use $V=D_{12,1}^{\mathrm{ext}}\otimes F^7$ heterotic string theory as the starting point.

First, we describe the intersection between the circle and reflection branches, denoted by $\mathcal{T}_{D_{12}}/\langle g\rangle$ in the figure.
The reflection branch here is defined as
\begin{equation}\label{eq:ai-rank-zero-so24-action}
  \mathcal M_{\rm refl}=\frac{\left(V=D_{12,1}^{\mathrm{ext}}\otimes F^7\right)\otimes\mathcal W_{\rm circ}}
                    {\langle g\rangle},\qquad
  g=\big\{(X,\bar\psi)\mapsto-(X,\bar\psi)\big\}
                    \times g_{\mathfrak{so}(24)}\times g_{\mathfrak{so}(8)},
\end{equation}
at $A_{q_4}=0$, where $\psi$ in $S^1$ combined with $F^7$ in $V$ forms the $\mathfrak{so}(8)$ current algebra (whose charge is denoted by ($q_1,q_2,q_3,q_4$)), and $A_{q_4}$ is the Wilson line in the $q_4$ direction.
Here $g_{\mathfrak{so}(24)}$ is reflection in the $\mathfrak{so}(24)$ charge lattice, and $g_{\mathfrak{so}(8)}$ acts on the states with the $\mathfrak{so}(8)$ charge as
\begin{align}
    &g_{\mathfrak{so}(8)}:\ \ket{q_1,q_2,q_3,q_4}\ \mapsto\ e^{i\pi q_4}\ket{-q_1,-q_2,-q_3,q_4}.
\end{align}
From the above, we see that the Wilson lines other than the one in the $q_4$ direction are even under $g$, and hence they survive as exactly marginal operators.

\subsection{\texorpdfstring{$\mathcal{T}_{D_{12}}/\langle g\rangle$}{T\_D12/g} as the intersection of the circle and reflection branches}
\label{sec:ai-rank-zero-pi-circle}

To show that $\mathcal{T}_{D_{12}}/\langle g\rangle$ belongs to both the circle and the reflection branches, we use the argument similar to the main text.
Namely, we show that orbifolding by the twist and shift related by conjugation, leads to the reflection and circle branch, respectively.

We start from (internal part of) the 9d theory $\mathcal{T}_{D_{12}}$:
\begin{align}
    \label{eq:ai-rank-zero-td12}
    \mathcal{T}_{D_{12}}:\,V\otimes\mathcal W_{\mathrm{sa}}(1)=D_{12,1}^{\mathrm{ext}}\otimes F^{10}\otimes \overline{F^3},
\end{align}
corresponding to the three-free-fermion point of the super-affine branch.
This is the lattice CFT times $\overline{F}$, where the momentum lattice $\Gamma$ is odd unimodular of signature $(17,1)$.
The reflection $g$ separately acts on $D_{12,1}^{\mathrm{ext}}$, $F^{10}$, and $\overline{F^3}$.\footnote{
The action of $g$ is the same as in Eq.~\eqref{eq:ai-rank-zero-so24-action} but $X$ is expressed in terms of the fermions.
As argued in Sec.~\ref{sec:type-classification}, the circle branch and the free-fermion point are connected by the Wilson line in the $q_1$ direction, which is not projected out by $g$.
}
As in the main text, due to $SO(3)$ symmetry, twist on $\overline{F^3}$ is conjugate to the shift.
Similarly, since the action on $D_{12,1}^{\mathrm{ext}}$ and $F^{10}$ are the inner automorphism with the phase, these are conjugate to an element of the maximal torus, i.e., a shift.
By denoting the total shift by $\delta$, the orbifolded theory is again a lattice CFT (times $\overline{F}$), whose momentum lattice $\Gamma_\delta$ is
\begin{align}
  \Gamma_\delta=\Gamma_0\cup(\Gamma_0+\delta),\quad
  \Gamma_0=\{x\in\Gamma:\ \delta\cdot x\in\mathbb Z\}.
  \label{eq:ai-rank-zero-pi-lattice}
\end{align}
The lattice $\Gamma_\delta$ is again an odd unimodular lattice.
Because $\delta$ is of order two and $\delta^2\in\mathbb Z$,\footnote{This is required for the level-matching condition. In the current setting, \#(sign flips in left-mover)$-$\#(sign flips in right-mover)$=16$ in terms of the real dimension. Two sign flips in terms of the real dimension correspond to one half shift, and hence we get $\delta^2=8\times(1/2)^2=2$.} $\Gamma_0$, which is a sublattice of $\Gamma$ with index $2$, becomes unimodular combined with $\Gamma_0+\delta$.
This lattice is odd because $\delta$ acts trivially on $F^2$ inside $F^{10}$, and $F^2$ contains norm one vectors.
Since the odd unimodular lattice of signature $(17,1)$ is unique up to $O(17,1)$ transformations~\cite{Serre:1973,Lerche:1988np}, this shifted orbifold corresponds to the circle branch of non-supersymmetric heterotic string~\cite{Ginsparg:1986wr,Fraiman:2023cpa}. 

\subsection{\texorpdfstring{$\mathcal{T}_{\mathrm{Higgs}}$}{T\_Higgs} as the intersection of the reflection and rank-\texorpdfstring{$0$}{0} branches}
\label{sec:ai-rank-zero-t-higgs}

We start from a 9d internal theory $\mathcal{T}_{A_{15}}$,
\begin{align}
    \label{eq:ai-rank-zero-ta15}
    \mathcal{T}_{A_{15}}:\,A_{15,1}^{\mathrm{ext}}\otimes F^{4}\otimes \overline{F^3}.
\end{align}
Starting from $\mathcal{T}_{D_{12}}$ in Eq.~\eqref{eq:ai-rank-zero-td12}, we can reach $\mathcal{T}_{A_{15}}$ in Eq.~\eqref{eq:ai-rank-zero-ta15} keeping $A_{q_4}=0$ as both momentum lattices are of the form $\Gamma'\oplus\mathbb{Z}e_4$, where $e_4$ is the unit vector in the $q_4$ direction and $\Gamma'$ is the odd unimodular lattice of signature $(16,1)$.
By orbifolding with the shift vector
\begin{align}
    h=\bigg(\left(\frac{1}{4}\right)^8,\left(-\frac{1}{4}\right)^8;\frac{1}{2},0;\frac{1}{2}
    \bigg),
\end{align}
we get another CFT based on the odd unimodular lattice (hence in the circle branch).
Here, the first $16$ entries of $h$ are the $\mathfrak{su}(16)$ charge $p_{A_{15}}$, the next $2$ entries are the $\mathfrak{so}(4)$ charge $(q_f,q_4)$, and the last entry is the ($\mathfrak{so}(2)$ part of) $\mathfrak{so}(3)$ charge $p_R$.
As $q_4$ direction remains intact, $\mathcal{T}_{D_{12}}$ is connected to $\mathcal{T}_{A_{15}}/\langle h\rangle$ keeping $A_{q_4}=0$.
We also consider the twist by $g$:
\begin{align}
    g:\ket{p_{A_{15}};\,q_f,q_4;\,p_R}\mapsto e^{i\pi q_4}\ket{-p_{A_{15}};\,-q_f,q_4;\,-p_R},\quad
    \text{and}
    \quad \bar\psi\mapsto-\bar\psi.
\end{align}
This is the same as the $g$ in Eq.~\eqref{eq:ai-rank-zero-so24-action} since it flips the sign of all the left-moving charges except for $q_4$.

Since $h$ and $g$ commute, we can construct the $\mathbb{Z}_2\times\mathbb{Z}_2$ orbifold theory $\mathcal{T}_{\mathrm{Higgs}}=\mathcal{T}_{A_{15}}/\langle g,h\rangle$.
We know that $\mathcal{T}_{A_{15}}/\langle h\rangle$ is in the circle branch, and hence $\mathcal{T}_{\mathrm{Higgs}}$ is in the reflection branch.
Moreover, $q_4$ charge part is not touched by $h$, indicating that $\mathcal{T}_{A_{15}}/\langle g,h\rangle$ and $\mathcal{T}_{D_{12}}/\langle g\rangle$ are connected by radius and Wilson line (other than $q_4$ direction).

We next discuss the gauge algebra of $\mathcal{T}_{\mathrm{Higgs}}$.
The shift $h$ breaks $\mathfrak{su}(16)\oplus\mathfrak{so}(4)\oplus\mathfrak{so}(3)$ of $\mathcal{T}_{A_{15}}$ to $\mathfrak{su}(8)^2\oplus\mathfrak{u}(1)^4$, where the rank is not reduced by the shift.
Here, the last $\mathfrak{u}(1)$ corresponds to the graviphoton.
Then, the twist $g$ acts on the $\mathfrak{su}(8)^2$ as the charge conjugation, and projects out three $\mathfrak{u}(1)$s including the graviphoton (the remaining $\mathfrak{u}(1)$ is the $q_4$ direction).
The resulting gauge algebra is $\mathfrak{so}(8)\oplus\mathfrak{so}(8)\oplus\mathfrak{u}(1)$.\footnote{No gauge symmetry arises from the twisted sector because the sign of two of the right-moving fermions is flipped in all the twisted sectors (see also Eq.~\eqref{eq:ai-rank-zero-hg-fermions}).}

To move to the rank $0$ branch, we use the exactly marginal operators inherited from $\mathcal{T}_{A_{15}}$.
As in Sec.~\ref{sec:scft-c32}, we denote the fermions in $\overline{F^3}$ by $\bar\psi^{1,2,3}$, where $\bar\psi^1=\bar\psi$ and $e^{iX_R}\sim\bar\psi^2+i\bar\psi^3$.
In terms of them, $h$ and $g$ act as the $\pi$ rotations around the $1$- and $2$-axes,
\begin{align}
    h:(\bar\psi^1,\bar\psi^2,\bar\psi^3)\mapsto(\bar\psi^1,-\bar\psi^2,-\bar\psi^3),\qquad
    g:(\bar\psi^1,\bar\psi^2,\bar\psi^3)\mapsto(-\bar\psi^1,\bar\psi^2,-\bar\psi^3).
    \label{eq:ai-rank-zero-hg-fermions}
\end{align}
In this theory, we have the right-moving current $\bar J=i\bar\psi^3\bar\psi^1$ (one of the $\mathfrak{so}(3)$ currents), which is odd under $h$ and even under $g$.
We also have the left-moving $\mathfrak{su}(16)$ and $\mathfrak{so}(4)$ currents, among which ``$W$-bosons'' corresponding to $\mathfrak{su}(16)\to\mathfrak{su}(8)^2\oplus\mathfrak{u}(1)$ and $\mathfrak{so}(4)\to\mathfrak{u}(1)^2$ are odd under $h$.
Appropriate linear combinations of these currents are even under $g$.
For example, there are 64 $W$-boson states of $\mathfrak{su}(16)\to\mathfrak{su}(8)^2\oplus\mathfrak{u}(1)$ breaking, which are odd under $h$ and even under $g$.
We can pick 8 mutually commuting directions among them (choosing the root mixing the index $i$ and $i+8$ for $i=1,\ldots,8$ in $\mathfrak{su}(16)$).
Combined with $\bar J$, these deformations give the diagonal VEV of the $(\mathbf{8}_v,\mathbf{8}_v)$ bi-fundamental scalar of $\mathfrak{so}(8)\oplus\mathfrak{so}(8)$, which are exactly marginal operators because they are mutually commuting~\cite{Chaudhuri:1988qb,Forste:2003km}. For generic VEVs, $\mathfrak{so}(8)\oplus\mathfrak{so}(8)$ is completely broken.
Similarly, from $W$-bosons of $\mathfrak{so}(4)\to\mathfrak{u}(1)^2$ breaking, we have an exactly marginal scalar charged under the $\mathfrak{u}(1)$ of $\mathcal{T}_{\mathrm{Higgs}}$.
By giving a VEV to this scalar as well, the theory is deformed to the rank $0$ branch $\mathcal{M}_0$, as promised.

\section{\texorpdfstring{$\mathcal{W}_{\widetilde O}$}{W\_O-tilde} theory as an \texorpdfstring{$S_4$}{S4} orbifold}
\label{app:wtilde-o-orbifold}
In this appendix, we present the construction of the $\mathcal{W}_{\widetilde O}$ theory as an orbifold of the three free fermions by $S_4$.
As written in Sec.~\ref{sec:scft-c32}, the action of $S_4$ on the NS sector does not uniquely determine the action on the R sector. 
The ambiguity is given by the map $\sigma:S_4\to\mathbb Z_2$ defined by the sign of the permutation, $\operatorname{sgn}(g)=(-1)^{\sigma(g)}$.

\begin{figure}[htbp]
    \centering
    \begin{tikzpicture}[
        edge/.style={line width=0.7pt, draw=black!70},
        single/.style={postaction={decorate},
            decoration={markings, mark=at position 0.3 with {\arrow{Stealth[length=2.2mm]}}}},
        double/.style={postaction={decorate},
            decoration={markings,
                mark=at position 0.72 with {\arrow{Stealth[length=2.2mm]}},
                mark=at position 0.79 with {\arrow{Stealth[length=2.2mm]}}}},
        gline/.style={line width=1.1pt, draw=blue!60!black},
        gdash/.style={line width=1.1pt, draw=blue!60!black, dashed},
        hline/.style={line width=1.1pt, draw=red!70!black},
        hdash/.style={line width=1.1pt, draw=red!70!black, dashed},
        note/.style={font=\footnotesize, align=center}
    ]
        \fill[black!3] (0,0) rectangle (7,4.4);
        \draw[edge, single] (0,0) -- (7,0);
        \draw[edge, single] (0,4.4) -- (7,4.4);
        \draw[edge, double] (0,0) -- (0,4.4);
        \draw[edge, double] (7,0) -- (7,4.4);
        \node[note, below] at (3.5,-0.15)
            {spatial cycle: spin structure $a$};
        \node[note, rotate=90, above] at (-0.15,2.2)
            {temporal cycle: spin structure $b$};
        \draw[gline] (3.7,0) -- (3.7,4.4);
        \draw[gdash] (4.5,0) -- (4.5,4.4);
        \node[note, text=blue!60!black, anchor=south] at (3.7,4.45) {$g$};
        \node[note, text=blue!60!black, anchor=south west] at (4.2,4.45)
            {$(-1)^{F_s}$ if $\sigma(g)=1$};
        \node[note, text=blue!60!black, anchor=west] at (4.6,3.5)
            {$(-1)^{b\sigma(g)}$};
        \draw[hline] (0,1.2) -- (7,1.2);
        \draw[hdash] (0,2.0) -- (7,2.0);
        \node[note, text=red!70!black, anchor=west] at (7.1,1.2) {$h$};
        \node[note, text=red!70!black, anchor=west] at (7.1,2.0)
            {$(-1)^{F_s}$ if $\sigma(h)=1$};
        \node[note, text=red!70!black, anchor=south] at (1.7,2.05)
            {$(-1)^{a\sigma(h)}$};
        \fill (4.5,2.0) circle (1.7pt);
        \node[note, anchor=north west] at (4.55,1.95)
            {$(-1)^{\sigma(g)\sigma(h)}$};
    \end{tikzpicture}
    \caption{
    The torus for $Z_{ab}[g,h]$ in Eq.~\eqref{eq:scft-octahedral-twisted-def}.
    The spin structures are $a$ and $b$ along the spatial and temporal cycles, respectively.
    The solid blue line implements the twist by $g$, and the solid red line implements the insertion of $h$.
    In $\mathcal W_{\widetilde O}$, each of them is accompanied by a line of $(-1)^{F_s}$, drawn as a dashed line. 
    The dashed line is present when $\sigma(g)=1$ and/or $\sigma(h)=1$.
    Since the dashed line acts non-trivially on the R sector, the blue (red) dashed line gives the sign $(-1)^{b\sigma(g)}$ ($(-1)^{a\sigma(h)}$), and the crossing of the two $(-1)^{F_s}$ lines gives $(-1)^{\sigma(g)\sigma(h)}$.
    Their product is the phase in Eq.~\eqref{eq:scft-octahedral-twisted-def}.
    }
    \label{fig:ai-torus}
\end{figure}
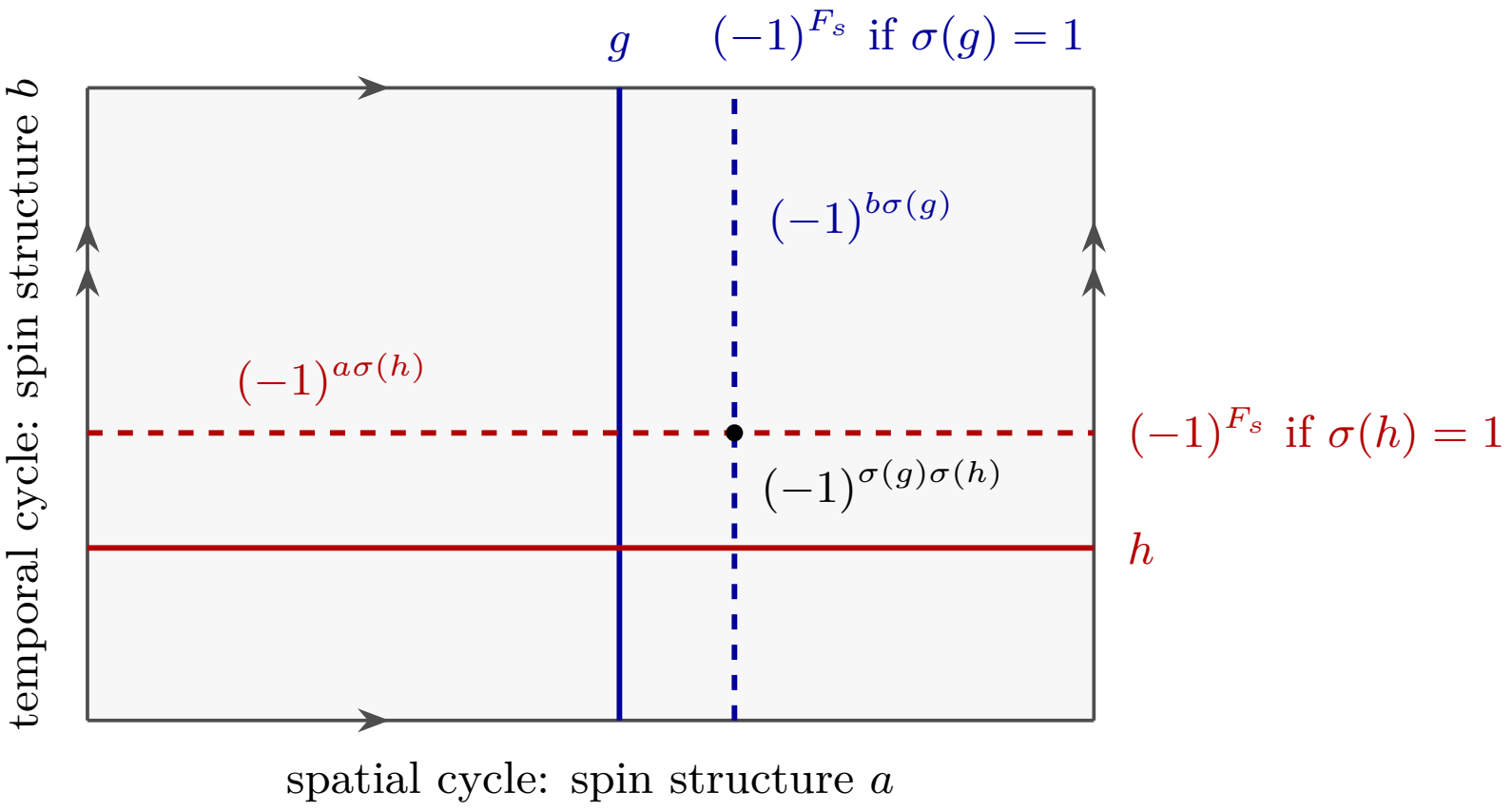

Let us consider the torus partition function $Z_{ab}[g,h]$ with the spin structures $(a,b)$, where $g$ and $h$ are the holonomies along the spatial and temporal cycles, respectively.
Here, as in the main text, $a,b=0,1$ denote the NS and R spin structures, respectively.
The non-trivial action on the R sector means that the partition function has the additional phase $(-1)^{a\sigma(h)}$ in the untwisted sector.
Then, the phases in the twisted sectors are determined from the modular invariance up to the stacking of the Arf theory.
See also Figure~\ref{fig:ai-torus} for the geometric interpretation of the phase.
To summarize, we get
\begin{align}
    Z^{\mathcal W_{\widetilde O}}_{ab}
    &=\frac{1}{24}\sum_{\substack{g,h\in S_4\\ gh=hg}}
    (-1)^{a\sigma(h)+b\sigma(g)+\sigma(g)\sigma(h)}\,Z_{ab}[g,h].
    \label{eq:scft-octahedral-twisted-def}
\end{align}
We have the partition function of $\mathcal W_O$ when all the phases are trivial. 

In a non-Abelian orbifold~\cite{Dixon:1985jw,Dixon:1986jc}, the twisted sectors are labeled by the conjugacy classes $[g]$, and the sector twisted by $g$ is projected by the centralizer $C_{S_4}(g)$.
Consequently, the partition function~\eqref{eq:scft-octahedral-twisted-def} becomes
\begin{align}
    Z^{\mathcal W_{\widetilde O}}_{ab}
    &=\sum_{[g]}\mathcal Z_{[g];ab},
    &\mathcal Z_{[g];ab}
    &=\frac{1}{|C_{S_4}(g)|}\sum_{h\in C_{S_4}(g)}
      (-1)^{a\sigma(h)+b\sigma(g)+\sigma(g)\sigma(h)}\,Z_{ab}[g,h].
    \label{eq:ai-sector-sum}
\end{align}
The conjugacy classes of $S_4$ and their centralizers are listed in Table~\ref{tab:ai-s4-classes}.

\begin{table}[htbp]
    \centering
    \footnotesize
    \renewcommand{\arraystretch}{1.25}
    \begin{minipage}[t]{0.60\textwidth}
    \centering
    \setlength{\tabcolsep}{4pt}
    \begin{tabular}[t]{@{}l l c l c@{}}
        \toprule
        Sector & Representative & Size & Centralizer & $\sigma$ \\
        \midrule
        untwisted & $e$ & $1$ & $S_4$ & $0$ \\
        transposition & $(12)$ & $6$ & $\mathbb{Z}_2\times\mathbb{Z}_2$ & $1$ \\
        double transposition & $(12)(34)$ & $3$ & $D_4$ & $0$ \\
        $3$-cycle & $(123)$ & $8$ & $\mathbb{Z}_3$ & $0$ \\
        $4$-cycle & $(1234)$ & $6$ & $\mathbb{Z}_4$ & $1$ \\
        \bottomrule
    \end{tabular}
    \end{minipage}\hfill
    \begin{minipage}[t]{0.38\textwidth}
    \centering
    \setlength{\tabcolsep}{4pt}
    \begin{tabular}[t]{@{}l c l c@{}}
        \toprule
        Representative $h$ & Size & $\langle(12)(34),h\rangle$ & $\sigma$ \\
        \midrule
        $e$ & $1$ & $\mathbb{Z}_2$ & $0$ \\
        $(12)(34)$ & $1$ & $\mathbb{Z}_2$ & $0$ \\
        $(1324)$ & $2$ & $\mathbb{Z}_4$ & $1$ \\
        $(13)(24)$ & $2$ & $\mathbb{Z}_2\times\mathbb{Z}_2$ & $0$ \\
        $(12)$ & $2$ & $\mathbb{Z}_2\times\mathbb{Z}_2$ & $1$ \\
        \bottomrule
    \end{tabular}
    \end{minipage}
    \caption{
    Left: Conjugacy classes and centralizers of $S_4$.
    The centralizer $\mathbb{Z}_2\times\mathbb{Z}_2$ of $(12)$ is generated by $(12)$ and $(34)$, and $D_4$ is the dihedral group of order eight.
    Right: Conjugacy classes of the centralizer $D_4$ of $(12)(34)$.
    The third column is the group generated by $(12)(34)$ and the representative $h$.
    In both panels, the size is the number of elements in the class, and $\sigma$ is defined by $\operatorname{sgn}(g)=(-1)^{\sigma(g)}$.
    }
    \label{tab:ai-s4-classes}
\end{table}

The contributions of the five conjugacy classes are 
\begin{align}
    \mathcal Z_{[e];ab}
    &=\frac1{24}\Bigl[Z_{ab}[e,e]+3B^{(2)}_{ab}(0,1)+8B^{(3)}_{ab}(0,1)
      +6(-1)^a\bigl(B^{(2)}_{ab}(0,1)+B^{(4)}_{ab}(0,1)\bigr)\Bigr],
    \label{eq:ai-sector-untwisted}\\[2mm]
    \mathcal Z_{[(12)];ab}
    &=\frac{(-1)^b}4\Bigl[B^{(2)}_{ab}(1,0)-(-1)^aB^{(2)}_{ab}(1,1)
      +\bigl(1-(-1)^a\bigr)B^{(2,2)}_{ab}\Bigr],
    \label{eq:ai-sector-t}\\[2mm]
    \mathcal Z_{[(12)(34)];ab}
    &=\frac18\Bigl[B^{(2)}_{ab}(1,0)+B^{(2)}_{ab}(1,1)
      +2(-1)^aB^{(4)}_{ab}(2,1)
      +2\bigl(1+(-1)^a\bigr)B^{(2,2)}_{ab}\Bigr],
    \label{eq:ai-sector-s}\\[2mm]
    \mathcal Z_{[(123)];ab}
    &=\frac13\sum_{v=0}^{2}B^{(3)}_{ab}(1,v),
    \label{eq:ai-sector-r}\\[2mm]
    \mathcal Z_{[(1234)];ab}
    &=\frac{(-1)^b}4\sum_{v=0}^{3}(-1)^{(a+1)v}B^{(4)}_{ab}(1,v),
    \label{eq:ai-sector-w}
\end{align}
where we define
\begin{align}
    B^{(n)}_{ab}(u,v)
    &=Z_{ab}[R_n^u,R_n^v]
    =\left|f_{ab}\,D_{ab}\!\left(\frac un,\frac vn\right)\right|^2,
    \qquad u,v=0,\ldots,n-1,
    \label{eq:ai-rotation-block}\\
    D_{ab}(x,y)
    &=\frac{1}{\eta}\sum_{m\in\mathbb Z}
      q^{\frac12(m+\frac a2+x)^2}
      e^{2\pi i(m+\frac a2+x)(\frac b2+y)},
    \notag
\end{align}
where $R_n$ is a rotation by $2\pi/n$, and $u$ and $v$ are the twists along the spatial and temporal cycles, respectively.
The factor $f_{ab}$ corresponds to the fermion along the rotation axis, and $D_{ab}$ corresponds to the two fermions in the rotation plane, with $D_{ab}(0,0)=f_{ab}^2$.
We also define
\begin{align}
    B^{(2,2)}_{ab}=Z_{ab}[(12)(34),(13)(24)]
    =\left|f_{a,b+1}f_{a+1,b}f_{a+1,b+1}\right|^2=2\delta_{a1}\delta_{b1},
\end{align}
corresponding to $\pi$ rotations around two orthogonal axes, where no fermion is left invariant.
The spin-structure indices of $f_{a,b+1}$ are understood modulo two.

Eqs.~\eqref{eq:ai-sector-untwisted}--\eqref{eq:ai-sector-w} are understood in the following way.
For example, the untwisted sector~\eqref{eq:ai-sector-untwisted} has the five terms, each corresponding to the five conjugacy classes in Table~\ref{tab:ai-s4-classes}.
The terms weighted by $(-1)^a$ are those with $\sigma(h)=1$.
Similarly, the terms in Eq.~\eqref{eq:ai-sector-s} correspond to the five conjugacy classes of the centralizer $D_4$ of $(12)(34)$ (right panel of Table~\ref{tab:ai-s4-classes}). 

By summing over all the contributions, we obtain the partition function of $\mathcal W_{\widetilde O}$ in Eq.~\eqref{eq:scft-octahedral-twisted-closed}.

\clearpage
\bibliographystyle{JHEP}
\bibliography{reference}
\end{document}